\documentclass[twocolumn,amsmath,raggedbottom]{aastex702}
\usepackage{needspace}

\shorttitle{Brightness distribution of \textnormal{\textit{Roman}} TNO candidates}
\shortauthors{Bolin et al.}
\journalinfo{Draft for The Astronomical Journal}
\newcommand{\rst}{\textit{Roman}}
\newcommand{\poh}{Pinho~106}

\newcommand{\uncatobj}{J201106.39$-$195417.5}
\newcommand{\ash}{\ensuremath{\mathrm{arcsec}\,\mathrm{hr}^{-1}}}
\newcommand{\kmsu}{\ensuremath{\mathrm{km}\,\mathrm{s}^{-1}}}
\newcommand{\dc}{\ensuremath{\Delta\chi^2}}
\newcommand{\snk}{\ensuremath{S_\kappa}}
\begin{document}
\lefthyphenmin=2\righthyphenmin=3
\title{The Brightness Distribution of Faint Trans-Neptunian Object Candidates (F146~$\approx 28$~AB) from a Single Deep, Wide-Field \textit{Roman Space Telescope} Visit}
\correspondingauthor{Bryce T. Bolin}
\author[0000-0002-4950-6323]{Bryce T. Bolin}
\affiliation{Eureka Scientific, Inc., 2452 Delmer Street, Suite 100, Oakland, CA 94602-3017, USA}
\email[show]{bolin.astro@gmail.com}
\author[0000-0002-8262-2924]{Michael W. Coughlin}
\affiliation{Minnesota Institute for Astrophysics, School of Physics and Astronomy, University of Minnesota, Minneapolis, MN 55455, USA}
\email{cough052@umn.edu}
\author[0009-0009-7000-8343]{Antoine Le Calloch}
\affiliation{Minnesota Institute for Astrophysics, School of Physics and Astronomy, University of Minnesota, Minneapolis, MN 55455, USA}
\email{alecallo@umn.edu}
\author[0000-0001-7357-0889]{Argyro Sasli}
\affiliation{Minnesota Institute for Astrophysics, School of Physics and Astronomy, University of Minnesota, Minneapolis, MN 55455, USA}
\email{asasli@umn.edu}

\begin{abstract}
Serendipitous detections of distant solar system objects in space-based surveys can constrain the faint end of the trans-Neptunian luminosity function and the radial extent of the Kuiper belt. A single \textit{Nancy Grace Roman Space Telescope} visit near the ecliptic yielded 153 trans-Neptunian object candidates as faint as F146~$=28.99$~AB. Counts roughly double per magnitude from F146~$=26$ to 28 ($\alpha=0.32\pm0.09$~mag$^{-1}$). We detect 59 candidates at F146~$\geq28$, but declining completeness leaves any turnover unresolved. Assuming a geometric albedo of 0.10, we estimate diameters of 25--155~km (median 53~km) for the 21 candidates with distances constrained to 30--60~au. At $28\leq\mathrm{F146}<28.5$, the 95\% upper limit on the fraction beyond 60~au ranges from 22\% to 41\%, depending on the radial model. A separate multiday \rst\ survey places eight brighter candidates beyond 60~au, including three at 91--100~au with estimated diameters of 160--264~km for the same albedo.
\end{abstract}

\section{Introduction}\label{sec:intro}

The brightness distribution of trans-Neptunian objects (TNOs) near the ecliptic reflects both their sizes and their distances from the Sun. At a given apparent magnitude and albedo, an object at 80~au has about four times the diameter of one at 40~au. Discovery distances therefore help distinguish small Kuiper belt objects (KBOs) from larger bodies in the outer belt \citep{Gladman01}. Subaru observations along the \textit{New Horizons} trajectory suggest an excess of candidates at heliocentric distances $r\gtrsim70$~au \citep{Fraser24}.

Neptune's migration may have implanted the hot classical population from an inner disk, while most cold classicals formed near their present orbits \citep{Morbidelli20}. The inclination distribution constrains the migration timescale \citep{Nesvorny15a}, and encounters with massive planetesimals affect the relative numbers of resonant and nonresonant objects \citep{Nesvorny16}.

Multiyear astrometry separates heliocentric distance from semimajor axis. For example, 2013~SY$_{99}$ has perihelion $q=50.0$~au and semimajor axis $a=730\pm40$~au \citep{Bannister17}. The Outer Solar System Origins Survey (OSSOS) tracked 838 objects over 155~deg$^2$ \citep{Bannister16,Bannister18}. The 812 TNOs in the six-year Dark Energy Survey (DES) catalog have a median arc of 4.2~yr \citep{Bernardinelli22}. The Vera C. Rubin Observatory's Legacy Survey of Space and Time should provide multiyear astrometry for tens of thousands of TNOs, scattered disk objects and Centaurs combined \citep{RubinSSSC20}.

Shifting and stacking exposures along trial paths reveals objects too faint for individual images \citep{Gladman98,Fuentes08,Fuentes09,Fraser09}. A maximum-likelihood search of 150~deg$^2$ with the Dark Energy Camera (DECam) found 39 new KBOs \citep{Whidden19}. The DECam Ecliptic Exploration Project (DEEP) linked 2--4~hr sequences across seasons, including one object at 76~au \citep{Trilling24,Trujillo24,Smotherman24}. Subaru searches yielded 84 candidates \citep{Yoshida24}, and \citet{Shibukawa26} used a convolutional neural network to reject artifacts in stacks of varying depth.

Spacecraft motion can reveal distances on short arcs. In 0.02~deg$^2$ of \textit{Hubble Space Telescope} (HST) imaging, \citet{Bernstein04} found three new TNOs. Following curved paths over 15 days revealed two more \citep{Napier26}. HST orbital parallax gave distances in less than a day \citep{Fuentes10}, and fields $5^\circ$--$20^\circ$ off the ecliptic sampled higher inclinations \citep{Fuentes11}. \citet{Eduardo26} detected 27 TNOs in 0.05~deg$^2$ with the \textit{James Webb Space Telescope} (\textit{JWST}). Three epochs over 10 days revealed reflex acceleration. HST observations supplied optical colors \citep{Morgan26}.

Earlier forecasts for the \textit{Nancy Grace Roman Space Telescope} (\rst) emphasized repeated microlensing observations \citep{Gould14}. Here we measure the faint end of the apparent brightness distribution in one 13.77~hr ecliptic sequence. We use track curvature to constrain individual distances and the distribution of angular speeds to limit the fraction beyond 60~au. A separate multiday survey probes that distance range at brighter magnitudes.

\section{Observations and sample selection}\label{sec:obs}
\subsection{The ecliptic field}

We analyzed the Ecliptic-Plane Moving-Object Study (Dataset~K) of \rst\ commissioning \href{https://www.stsci.edu/roman-program-info/program/?program=1083}{program~1083} (Cycle~0, PI Christina Hedges). The archive lists three consecutive undithered visits, one per filter \citep{STScI26}. Here a single visit denotes their combined 13.77~hr arc. The Wide Field Instrument (WFI) pointing is centered at $\alpha=303\fdg12$, $\delta=-19\fdg93$ (J2000), just $0\fdg026$ north of the ecliptic. The 18 active detectors cover 0.26789~deg$^2$ before masking (Figure~\ref{fig:field}).

On 2026 September 30 and October 1, \rst\ obtained 24 F146, 48 F106 and 48 F158 exposures of 294.11~s each, totaling 9.80~hr on source (Table~\ref{tab:log}). F106 samples the middle of the arc. The separation between F146 and F158 supplies most of the leverage on curvature.

\subsection{Astrometry and photometry}\label{sec:cat}

We measured slow candidates in calibrated Level~2 images. For asteroids we used raw readouts to avoid cosmic-ray rejection. We registered each detector exposure to at least 23 Gaia Data Release 3 stars \citep{Gaia23}. Appendix~\ref{app:processing} describes the registration checks and one WFI10 exclusion.

Of 50,202 object--exposure pairs in the third catalog release, 16,950 belong to distant candidates. Their 3,960 positions comprise 2,458 single exposures and 1,502 groups shifted along the tracks to reach a signal-to-noise ratio (S/N) near seven where possible. We fitted the measured centroids directly to preserve curvature.

We fitted a stellar point-spread function (PSF) and converted inverse-variance-weighted mean flux densities in each filter to AB magnitudes. The quoted errors exclude a 5\% flux-scale uncertainty. For ROMAN-1083E-106 (\poh), we measured all 120 positions individually. It moved 7\farcs98 over the visit and 0\farcs048 during one integration (Figure~\ref{fig:images}).

\subsection{The moving-object sample}\label{sec:sample}

Of 621 tracks, 468 have asteroid-like motions, including 58 matches to Jet Propulsion Laboratory (JPL) ephemerides. Of the remaining 410, 255 appear in multiple filters and 155 in one. The 153 slower tracks are distant candidates without JPL identifications in the catalog.

The initial search treated each filter separately. We subtracted the median of the filter's exposures and stacked the residuals along trial motions of 0.12 to 1.9~\ash\ westward along the ecliptic and up to 0.4~\ash\ across it; we kept candidates with S/N~$\geq6.5$ moving at 0.2~\ash\ or faster, and required positions and motions to agree in at least two filters. This left 131 candidates, of which we rejected three by eye because their motions of 0.3 to 0.4~\ash, mostly southward, match no bound distant orbit in this field. The same search with shuffled exposure times gave one candidate, which moves in the same way.

Combining all available bands yielded 25 candidates beyond the initial 128, but the second search required motion within 0.03~\ash\ of one of the first 128. This cut reduces sensitivity to slow objects. Each addition has only two or three positions. We therefore track the two samples separately (Appendix~\ref{app:cat}).

The sample includes all 30 candidates of \citet{Pinho26} and all 22 retained by \citet{Mathur26}. Both searches used the same images and provide no additional epochs.

The distant candidates move at 0.563--1.184~\ash\ (median 0.826~\ash), compared with a median 14.67~\ash\ for the asteroids (Figure~\ref{fig:motion}). The 148 candidates with F146 photometry span 23.72--28.99~mag.

\section{Distances from track curvature}\label{sec:dist}
\subsection{Reflex motion and distance}

Both transverse orbital velocity and observer motion contribute to the apparent rate \citep{Jewitt93,BK00}. At the field center, nearly ecliptic prograde circular orbits at 30, 40, 60 and 80~au give rates of 1.03, 0.86, 0.64 and 0.51~\ash, respectively (Figure~\ref{fig:motion}). This approximation places \poh\ near 68~au. At 60~au, a 1~\kmsu\ change in transverse velocity shifts the rate by up to 0.083~\ash, comparable to the difference between 60 and 70~au.

Track curvature provides a second distance estimate. Let $\vec R(t)$ be the heliocentric position of \rst\ and $P$ the projection onto the east and north axes perpendicular to the target direction $\vec s$. Removing the observer's uniform motion about $t_0$ gives the projected displacement
\begin{equation}
\vec B(t)=-P\left[\vec{R}(t)-\vec{R}(t_0)-
\dot{\vec{R}}(t_0)(t-t_0)\right].
\label{eq:bend}
\end{equation}
For a target at distance $\Delta$ from \rst, the first-order angular displacement is $\vec B(t)/\Delta$. Under nearly constant projected acceleration, the midpoint departs from the chord joining the endpoints by
\begin{equation}
b\simeq\frac{|P\ddot{\vec{R}}|\,T^2}{8\Delta}
\label{eq:sag}
\end{equation}
radians over a span $T$. In the direction of \poh, a target at $\Delta=40$~au would give $b\simeq57.9$~mas over 13.77~hr and only $\sim19$~mas through F106.

\begin{figure}[!t]
\centering
\includegraphics[width=\columnwidth]{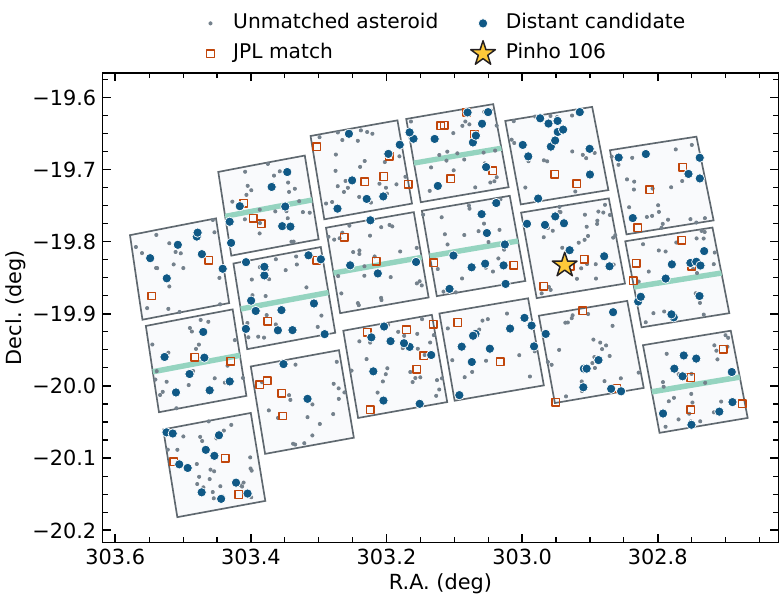}
\caption{The ecliptic field of program 1083. Outlines show the active areas of the 18 WFI detectors in the first F146 exposure. We plot each source at its catalog reference epoch. Gray and orange symbols denote the 410 unmatched asteroid candidates and 58 asteroids with JPL counterparts, respectively. Blue symbols show the 153 distant candidates. The star marks \poh\ on WFI14. The eight narrow teal strips show the images used for the artificial-source searches. Detector gaps and the strips are plotted to scale.}\label{fig:field}
\end{figure}

\begin{figure}[!t]
\centering
\includegraphics[width=\columnwidth]{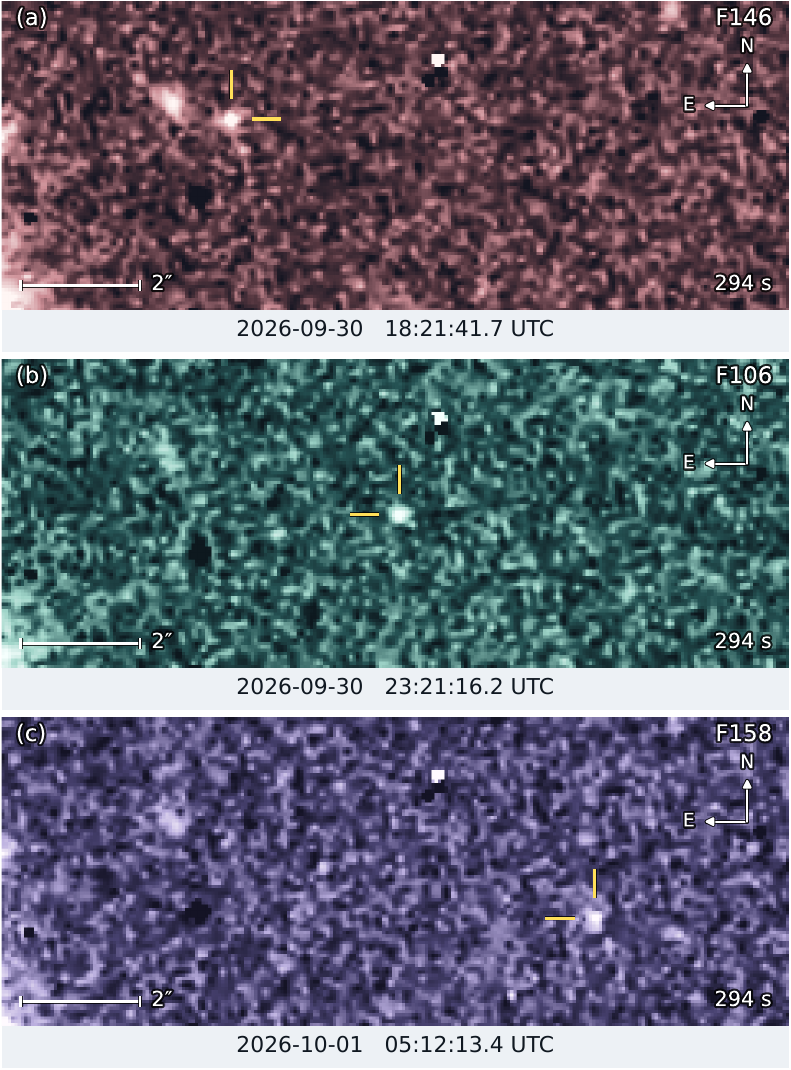}
\caption{Individual WFI14 images of \poh\ on September 30 and October 1 UT. The same $13\farcs20\times5\farcs17$ field is shown with north up and east to the left. Marks indicate the measured positions in exposures 24, 61 and 109 of the visit. We resampled the calibrated images at 0\farcs055 per displayed pixel and used an inverse hyperbolic sine stretch relative to the local sky. The colors identify the filters. No stationary-source image was subtracted. The object moved 6\farcs25 at position angle $257\fdg1$ between panels (a) and (c). The bars are 2\arcsec\ long.}\label{fig:images}
\end{figure}

\begin{figure*}[!t]
\centering
\includegraphics[width=.97\textwidth]{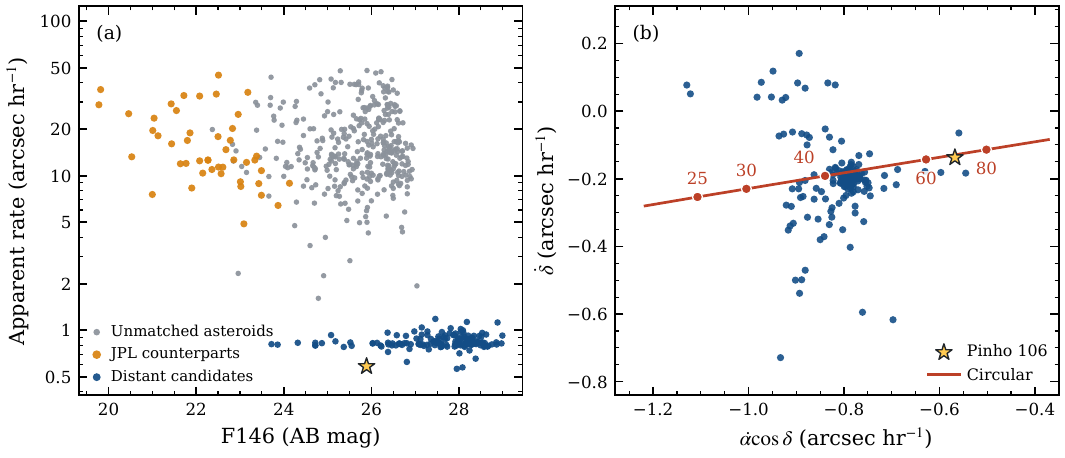}
\caption{(a) Apparent sky motion as a function of F146 magnitude for the 558 objects with F146 measurements. The 46 asteroids with JPL identifications in this subset are shown separately from the 364 unmatched asteroid candidates and 148 distant candidates. (b) East and north components of motion for all 153 distant candidates. The curve shows circular motion in the local prograde direction closest to the ecliptic at the field center, including the velocity of \rst. Numbers give heliocentric distances in au. The star in both panels denotes \poh. The catalog gives no individual rate uncertainties.}\label{fig:motion}
\end{figure*}

Using the JPL Horizons trajectory of \rst\ \citep{Giorgini96}, we fitted position, angular velocity and a common inverse range $\kappa=1/\Delta$ to both coordinates (Appendix~\ref{app:orbit}). Allowing either sign avoids forcing noise toward positive curvature. We measure its significance in the expected direction by $\snk=\hat{\kappa}/\sigma_\kappa$.

\subsection{Calibration with known asteroids}\label{sec:jpl}

\begin{figure*}[!t]
\centering
\includegraphics[width=.94\textwidth]{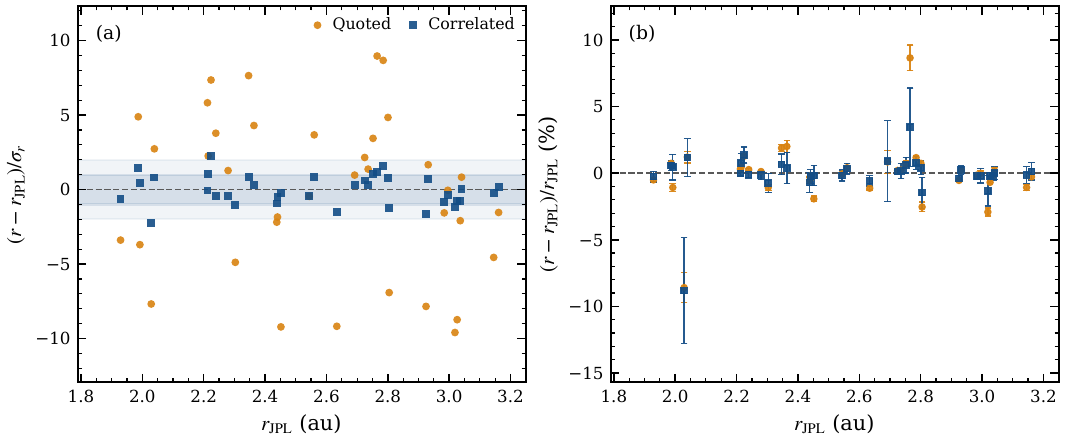}
\caption{Distances derived from the \rst\ measurements of 37 asteroids with arcs of at least 12~hr compared with independent JPL ephemerides. Orange circles use the tabulated errors. Blue squares include the filter offsets and time correlations in Equation~(\ref{eq:cov}). (a) Residuals in units of each fitted distance uncertainty. The bands extend to 1 and $2\sigma$. (b) Fractional differences with $1\sigma$ error bars from the local least-squares covariance. Each object appears once for each weighting scheme. The correlated model was informed by these asteroids.}\label{fig:asteroids}
\end{figure*}

We compared distances derived from \rst\ astrometry with Horizons predictions for the 37 identified asteroids observed over at least 12~hr (Figure~\ref{fig:asteroids}). With the quoted errors, only 4 and 10 agreed within 1 and $2\sigma$, respectively. The median absolute fractional difference (0.692\%) was four times the median formal uncertainty (0.172\%).

Because the filters were observed in sequence, an offset in one band can mimic acceleration. We included a 1.5~mas offset shared within each filter and a 1.0~mas drift correlated over 1.5~hr (Appendix~\ref{app:caltest}). The median absolute difference fell to 0.383\%, the median uncertainty rose to 0.548\%, and 25 and 35 of 37 distances agreed within 1 and $2\sigma$. We calibrated the drift on these asteroids, which lie at 1.93--3.16~au. Section~\ref{sec:plants} tests the method at TNO distances.

\subsection{Distances and orbital energies}\label{sec:profile}

A short arc admits orbits with widely different energies \citep{BK00,Virtanen01,Milani04}. At each trial $r$ from 3 to 160~au, we minimized $\chi^2$ over sky position and all heliocentric velocities up to the escape speed, including the zero-energy limit. The nominal 95\% profile set for one parameter contains every radius with $\dc\leq3.84$ relative to the overall minimum. We assigned no prior weights to radii or velocities.

Near perihelion an object with $a>30$~au may lie inside 30~au. Near aphelion the converse holds. We therefore test $r$ and $a$ separately (Appendix~\ref{app:bound}).

\section{The radial distribution of the candidates}\label{sec:radial}
\subsection{Cumulative distance constraints}

None of the 153 candidates requires $r>60$~au, although 107 permit it. To distinguish these cases at any threshold $R$, let $\mathcal R_j$ contain the radii allowed for candidate $j$ at $\dc\leq3.84$. We count
\begin{equation}
\begin{aligned}
N_{\rm req}(R)&=\sum_j {\cal I}(\min\mathcal R_j>R),\\
N_{\rm allow}(R)&=\sum_j {\cal I}(\max\mathcal R_j>R).
\end{aligned}
\label{eq:counts}
\end{equation}
The difference counts tracks compatible with both sides of $R$. These counts preserve disjoint solutions and carry no joint confidence level.

\begin{figure*}[!t]
\centering
\includegraphics[width=.97\textwidth]{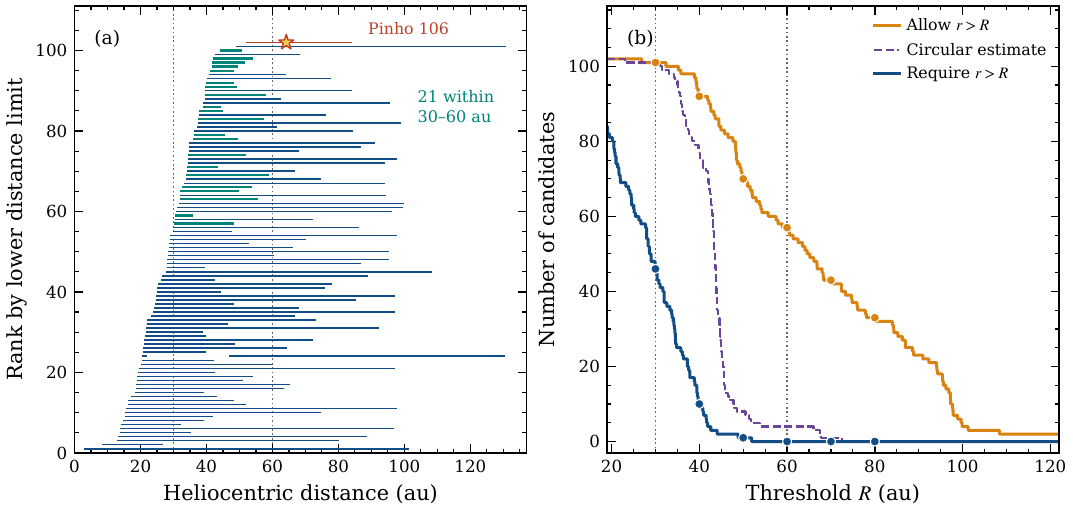}
\caption{Heliocentric distances of the 102 candidates measured at four or more epochs. (a) Each horizontal line shows the radii allowed by one track at $\dc\leq3.84$, ordered by the smallest allowed distance. Teal lines mark the 21 sets wholly within $30<r\leq60$~au. The star marks the full orbit fit of \poh. Vertical lines mark 30 and 60~au. (b) Counts of tracks requiring (blue) or allowing (orange) $r>R$ from Equation~(\ref{eq:counts}). Dots mark 10~au intervals from 30 to 80~au. The dashed curve uses circular orbits inferred from the apparent rates.}\label{fig:radial}
\end{figure*}

Among 102 tracks with at least four positions, 46, ten and one require $r>30$, 40 and 50~au, respectively, while 101, 92 and 70 allow those distances (Figure~\ref{fig:radial}). Of the 57 allowing $r>60$~au, 32 also allow $r\leq30$~au. Even $r>80$~au fits 33 tracks.

The 21 tracks confined to $30<r\leq60$~au have best fits of 32.8--47.3~au (median 41.55~au). Twelve exclude $r>50$~au. All 21 have at least 52 positions, F146~$\leq26.70$ and $\snk\geq5$. Alternative error models give 13--23 such tracks (Appendix~\ref{app:cat}).

\subsection{Distance, curvature and orbital energy}

Of the 46 tracks with $\snk\geq5$, 32 require $r>30$~au and 14 allow smaller distances (Table~\ref{tab:counts}). ROMAN-1083E-099 has the strongest curvature, $\snk=29.4$, with $r=38.85$--44.45~au. Even weak curvature can yield a distance limit if the observed rate would otherwise require a speed above escape.

Among the 102 well-sampled tracks, 85 disfavor $a\leq30$~au. Including the three-position arcs gives 105 lower limits above 30~au for $a$ and 48 for $r$, with 47 in common. For R1083S-04, $D_r(30~\mathrm{au})=6.41$, yet imposing $a\leq30$~au costs only $\dc=0.26$. Assuming circular orbits would place 151 of 153 objects beyond 30~au and four beyond 60~au.

\begin{deluxetable}{rrrrrr}
\tabletypesize{\footnotesize}
\setlength{\tabcolsep}{4pt}
\tablecaption{Constraints from the \rst\ visit\label{tab:counts}}
\tablehead{\colhead{Positions} & \colhead{Tracks} & \colhead{$\snk\geq5$} & \colhead{$r>30$} & \colhead{$a>30$} & \colhead{$r>60$}}
\startdata
$\geq4$ &102&46&46&85&0\\
3&36&0&2&20&0\\
2&15&\nodata&0&0&0\\
All&153&46&48&105&0
\enddata
\tablecomments{The last three columns count nominal 95\% lower limits in au. Entries for three positions are diagnostic. Two positions provide no curvature measurement.}
\end{deluxetable}

\begin{figure*}[!t]
\centering
\includegraphics[width=.89\textwidth]{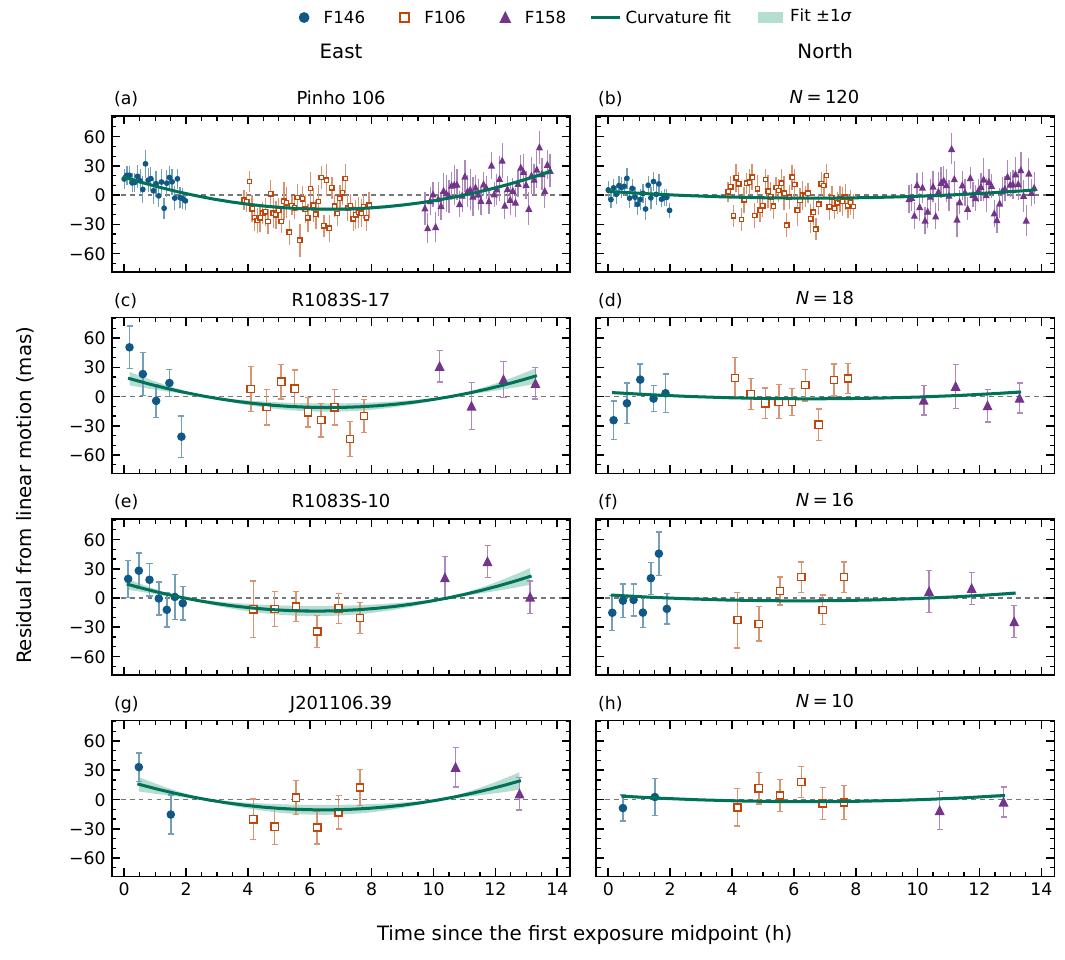}
\caption{Curvature in the four tracks with at least four positions, $\snk>2$ and a signed fit corresponding to $r>60$~au. Left and right panels give east and north positions after removing the separate best-fitting straight lines using Equation~(\ref{eq:cov}). Time is measured from MJD 61313.6826172 UTC. From top to bottom the rows show \poh, R1083S-17, R1083S-10 and \uncatobj. Bars give the quoted $1\sigma$ centroid errors. The curves show the projected observer motion including perspective, with the same linear trends projected out. Shading gives the uncertainty in the fitted amplitude alone. Positions measured in groups were adjusted by less than 0.27~mas for display at their mean epochs.}\label{fig:curves}
\end{figure*}

Twelve well-sampled tracks have signed curvature estimates corresponding to $r>60$~au. Four have $\snk>2$ (Figure~\ref{fig:curves}) and only \poh\ exceeds $3\sigma$. The largest penalty for imposing $r\leq60$~au is $D_r(60~\mathrm{au})=1.13$, below 3.84. Of the 107 tracks allowing $r>60$~au, 50 have only two or three positions. At 70~au, 91 still permit larger distances.

\section{Candidates with large inferred distances}\label{sec:individual}
\subsection{The distance of \poh}

\begin{deluxetable}{lcc}[!t]
\tabletypesize{\footnotesize}
\setlength{\tabcolsep}{5pt}
\tablecaption{Scalar orbital constraints for \poh\label{tab:elements}}
\tablehead{\colhead{Parameter}&\colhead{$\dc\leq1$}&\colhead{$\dc\leq3.84$}}
\startdata
$r$ (au)&57.21--72.98&51.89--84.03\\
$v_r$ (\kmsu)&$-3.84$ to $+3.93$&$-4.23$ to $+4.27$\\
$a$ (au)&$\geq58.79$&$\geq49.09$\\
$e$&$0$ to $1$&$0$ to $1$\\
$q$ (au)&26.70--68.07&11.40--68.12\\
$i$ (deg)&0.396--0.536&0.275--0.607\\
$\Omega$ (deg)&278.28--284.66&266.72--286.58
\enddata
\tablecomments{We varied all other parameters for each extremum. The endpoints in different rows need not describe the same orbit. The upper limit $e=1$ denotes approach to zero binding energy. The elements refer to the J2000 ecliptic at JD 2461314.0 TDB. We specify $r$ and $v_r$ at the central emission time.}
\end{deluxetable}

The 120 positions of \poh\ give $\snk=8.27$. The midpoint departs from the endpoint chord by $36.6\pm4.4$~mas, only $0.57\sigma$ below the 39.1~mas expected at 60~au. Figure~\ref{fig:curves} instead shows residuals about a fitted line.

A two-body orbit fit gives $r=64.19$~au at emission and $\Delta=63.78$~au at reception. The nominal 68\% and 95\% intervals for $r$ are 57.21--72.98 and 51.89--84.03~au (Table~\ref{tab:elements}). Fixing $r=60$~au costs only $\dc=0.32$. The short-arc approximation gives nearly identical 95\% limits of 51.90--84.00~au.

\subsection{The orbit of \poh}

\begin{figure*}[!t]
\centering
\includegraphics[width=.87\textwidth]{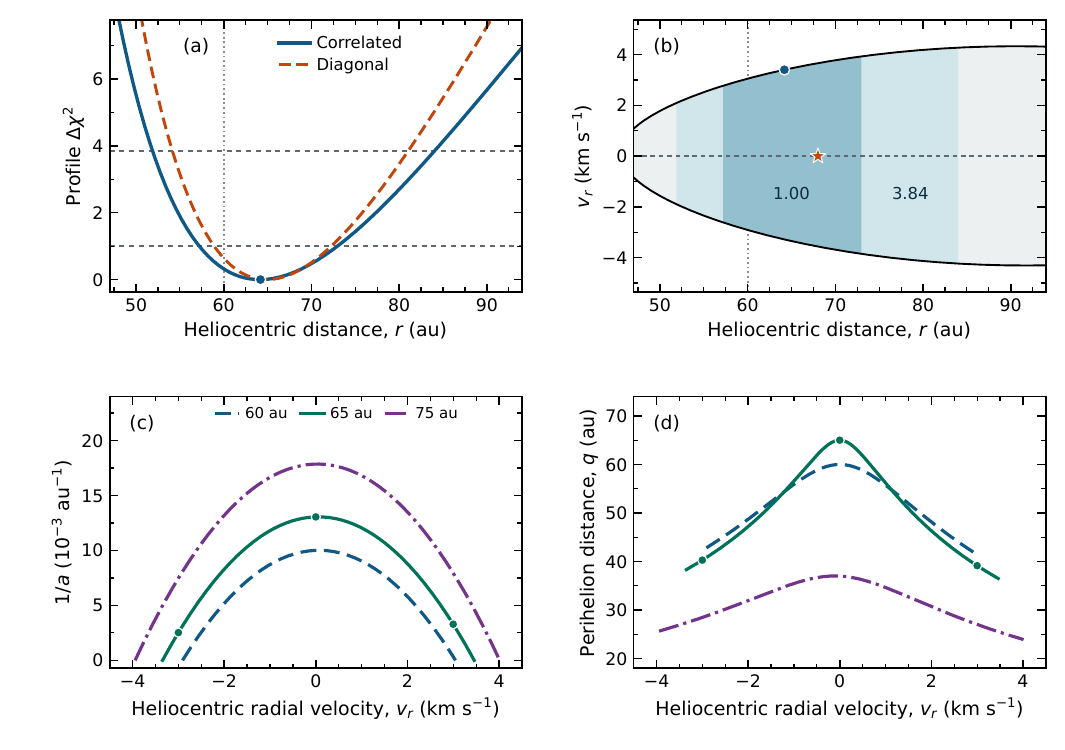}
\caption{Heliocentric orbits consistent with the 120 positions of \poh. (a) Increase in $\chi^2$ with distance after minimizing over the other parameters. The vertical dotted line marks 60~au. Solid and dashed curves use the correlated and diagonal errors, respectively. (b) Allowed radial velocities at the fitted angular parameters. The vertical bands correspond to scalar distance intervals from (a). The point at the escape boundary and the circular orbit (star) differ by only 0.23 in $\chi^2$. (c) Reciprocal semimajor axis and (d) perihelion distance for sections through the fitted family at fixed $r$. The examples at 65~au differ by 3~\kmsu\ in radial velocity between adjacent marked solutions. Elements are heliocentric at JD 2461314.0 TDB.}\label{fig:orbit}
\end{figure*}

The minimum lies at the escape-speed boundary, but a circular orbit with $a=68.02$~au fits almost as well ($\dc=0.23$, Figure~\ref{fig:orbit}). At $r=65$~au, radial velocities of $-3$, 0 and $+3$~\kmsu\ imply $a=396$, 76.6 and 304~au, respectively. All three have $\dc<0.015$ (Appendix~\ref{app:pinho}).

All nominal 95\% solutions have $i<0\fdg61$, but perihelia range from inside Uranus's orbit to beyond Neptune. The short arc precludes a dynamical classification, which requires testing for resonance and long-term changes in $a$ \citep{Gladman08}.

\subsection{Three fainter candidates and the shortest arcs}

For R1083S-17, R1083S-10 and \uncatobj, the measured curvatures of $2.67\sigma$, $2.60\sigma$ and $2.11\sigma$ give intervals of 39.0--95.6, 37.3--98.85 and 34.4--97.8~au, respectively. All three admit 60~au with $\dc<0.11$. Each track spans more than 12~hr but has at most 18 positions (Appendix~\ref{app:cat}).

For J201337.09$-$200857.4, inverting a $0.039\sigma$ curvature gives $\sim1500$~au. Its rate of 0.835~\ash\ would then imply a relative transverse speed of $\sim252$~\kmsu, incompatible with a bound orbit. Its three positions admit bound solutions at 28.75--96.00~au.

\section{Detection and distance sensitivity}\label{sec:plants}
\subsection{Blind recovery of artificial TNOs}

We planted 76,800 artificial objects in eight strips of calibrated WFI images covering 0.007406~deg$^2$ (2.76\% of the active area, Figure~\ref{fig:field}). An independent blind shift-and-stack search tested the distance fits \citep[e.g.,][]{Whidden19}. Section~\ref{sec:bright} tests the two catalog searches separately.

We sampled 16 distances from 20 to 150~au and 12 F146 magnitudes from 23 to 29.5, varying orbit, color, rotation and detector position (Appendix~\ref{app:inj}). We withheld the input paths until after fitting and counted sources lost at strip edges or outside the motion grid as missed.

\begin{figure*}[!t]
\centering
\includegraphics[width=.885\textwidth]{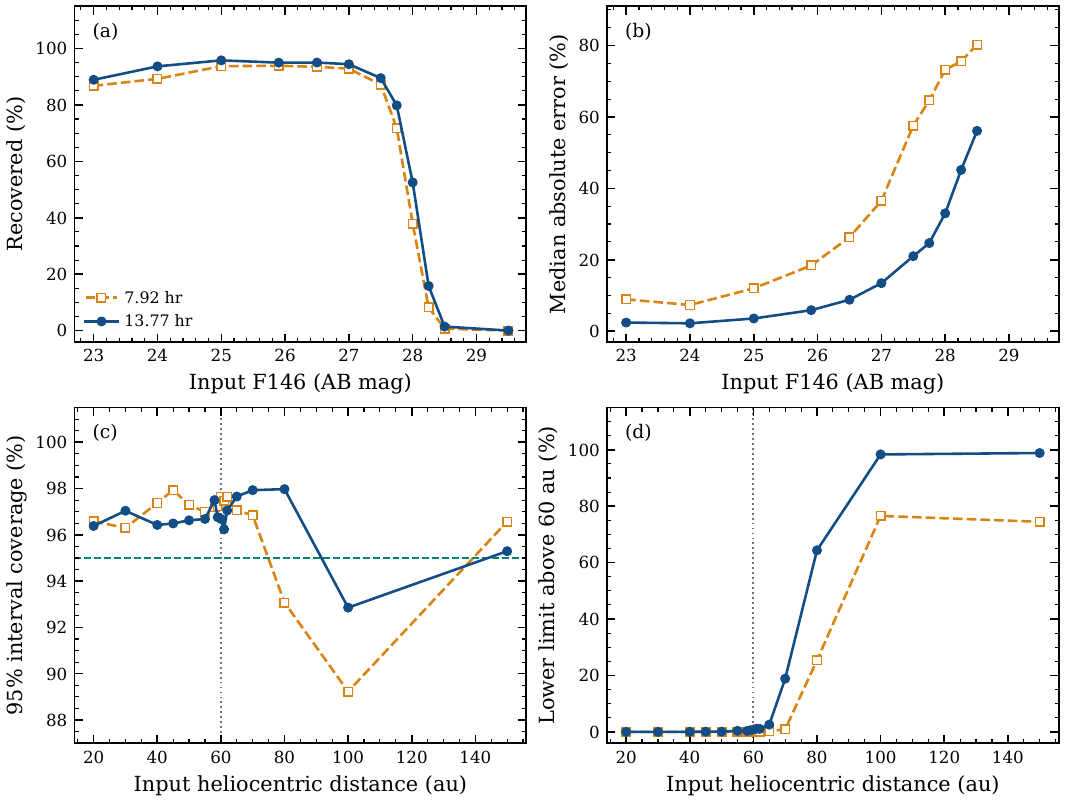}
\caption{Recovery of artificial TNOs using the first 72 (orange squares) and all 120 exposures (blue circles). (a) Fraction of the 6,400 input objects recovered at each reference F146 magnitude. (b) Median $|\hat r-r|/r$ among the recoveries. Neither search recovered objects at F146~$=29.5$. (c) Fraction of the recovered objects for which the input $r$ lies within the nominal 95\% profile set. The horizontal dashed line marks 95\%. (d) Fraction of recoveries with $D_r(60~\mathrm{au})>3.84$. The vertical dotted lines mark 60~au. Each radius includes 4,800 input orbits. We join sampled values to guide the eye. The two searches use the same planted sources and reuse eight backgrounds.}\label{fig:recovery}
\end{figure*}

Adding F158 extended the arc from 72 to 120 exposures. Recovery rose from 48,379 (63.0\%) to 51,334 (66.8\%), the median absolute fractional distance error fell from 20.6\% to 7.38\% and the median bias changed from $-8.62\%$ to $-2.20\%$ (Figure~\ref{fig:recovery}). The two sets of recoveries differ in membership.

In the full visit, recovery fell from 95.0\% at F146~$=25.9$ to 52.5\% at 28.0 and 15.8\% at 28.25. At magnitude 28 the median absolute fractional distance error was 33\%.

\subsection{Limiting magnitudes and effective area}\label{sec:depth}

\begin{figure*}[!t]
\centering
\includegraphics[width=.865\textwidth]{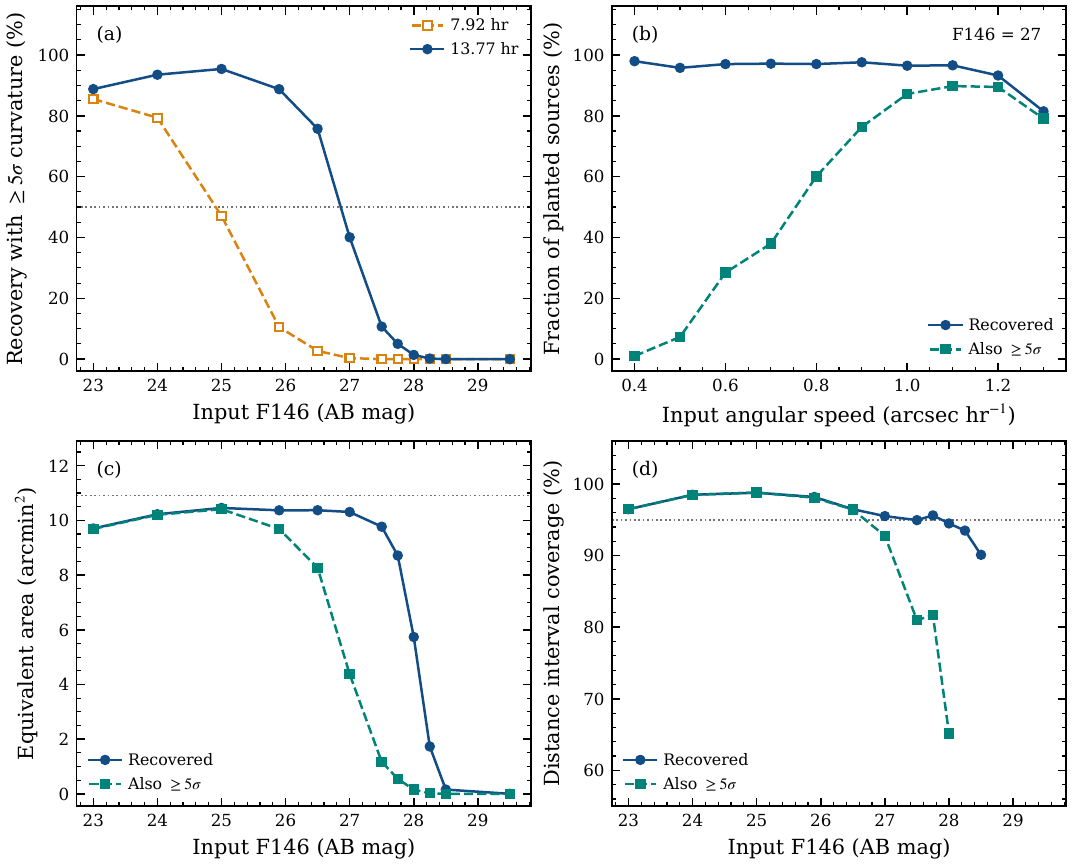}
\caption{Sensitivity of the independent search. (a) Fraction of all plants recovered with $\snk\geq5$. The dotted line marks 50\%. Panels (b)--(d) use the full visit. Blue circles denote all recoveries and teal squares the subset with $\snk\geq5$. (b) Efficiency at F146~$=27$ in bins of 0.1~\ash\ with at least 65 trials over the displayed range. (c) Equivalent area for the adopted placement distribution. The dotted line gives the area from which initial positions were drawn. (d) Fraction of the respective recoveries whose nominal 95\% intervals include the input distance, shown for samples of at least 50 recoveries. The dotted line marks 95\%. Each magnitude has the same number of inputs at each trial radius.}\label{fig:eff}
\end{figure*}

We measured recovery versus magnitude and angular speed \citep{Bernardinelli24} with and without a $\snk\geq5$ cut (Figure~\ref{fig:eff}). Adding F158 improved the 50\% detection limit from F146~$=27.91$ to 28.02 and the corresponding curvature limit from 24.91 to 26.86.

At F146~$=27$ we recovered 380 of 400 objects at 40~au and 386 of 400 at 80~au. Yet 327 yielded $5\sigma$ curvature at 40~au and only 33 at 80~au.

Weighting the 10.908~arcmin$^2$ placement area by the recovery fraction in each strip gives equivalent areas of 10.31 and 4.38~arcmin$^2$ for detection and $5\sigma$ curvature at F146~$=27$. At 28 the areas fall to 5.74 and 0.15~arcmin$^2$. These values apply only to the placement experiment (Appendix~\ref{app:inj}).

\subsection{Reliability of lower limits beyond 60 au}

The nominal 95\% intervals included the true distance for 49,602 of 51,334 recoveries (96.63\%). Coverage fell to 92.9\% at 100~au (Table~\ref{tab:eff}). Among 25,444 correctly linked objects inside 60~au, 44 (0.17\%) had false lower limits beyond 60~au. Of 3,354 recoveries at exactly 60~au, 26 had lower limits above 60~au.

At F146~$=28$, coverage fell from 94.5\% (3,177 of 3,362) to 65.2\% (58 of 89) after requiring $\snk\geq5$. At low S/N this cut favors upward fluctuations in inverse range and hence smaller inferred distances. We therefore included weak curvature measurements in Equation~(\ref{eq:counts}).

Only 85 of 3,325 recoveries at 65~au (2.56\%) excluded $r\leq60$~au. This fraction rose to 18.9\%, 64.4\% and 98.4\% at 70, 80 and 100~au. At 65~au and F146~$=25.9$, close to the fitted values for \poh, 383 of 393 recoveries showed $5\sigma$ curvature but only 13 excluded 60~au.

Shuffling exposures within each filter produced 131 accepted tracks, 51 with apparent lower limits beyond 60~au. Stricter sampling and fit criteria rejected all 131, at the cost of 9.1\% of genuine recoveries (Appendix~\ref{app:controls}). We retained the original cuts. Shuffling preserves some motion between filters and cannot establish the catalog contamination rate.

\subsection{Selection in the two catalog searches}\label{sec:bright}

\begin{figure*}[!t]
\centering
\includegraphics[width=.93\textwidth]{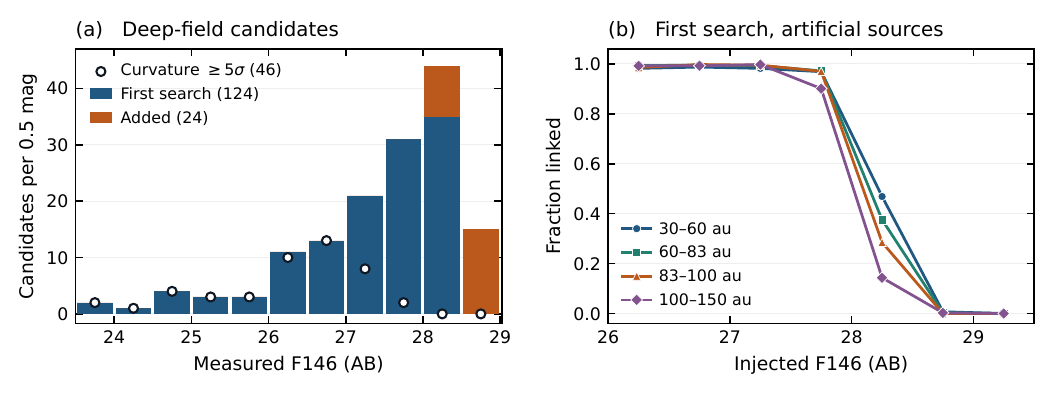}
\caption{Brightness and recovery in program 1083. (a) Measured F146 magnitudes for the two searches in 0.5~mag bins. Open circles count the subset with $\snk\geq5$. Five candidates lack F146 photometry. (b) Fraction of planted tracks linked across at least two filters in a separate run of the first search. Points are plotted at the centers of input magnitude bins. Distance bins include the lower endpoint. The curves omit plants inside 30~au. The two panels use different magnitude scales. The curves do not correct the combined counts in (a).}\label{fig:bright}
\end{figure*}

The median F146 magnitude is 27.76 (interquartile range 27.02--28.21). The 124 first-search measurements have a median of 27.57. The 24 additions with F146 measurements have a median of 28.55 and account for all 15 detections at F146~$\geq28.5$ (Figure~\ref{fig:bright}). Measurements near the limit may be $\sim0.1$~mag too faint.

Of 59 candidates with F146~$\geq28$, 47 have only two or three positions, none shows $5\sigma$ curvature and three require $r>30$~au. Four exclude $r>60$~au and 55 permit either side. The nominal 95\% intervals include both 40 and 80~au for one of 37 candidates brighter than 27, 24 of 52 from 27 to 28 and 48 of 59 at 28 or fainter (Table~\ref{tab:cat}). Of those 48, 44 have only two or three positions.

In a separate test of the first catalog search, we added 33,582 tracks before median subtraction. The automated search linked 20,539 across filters, reaching 50\% at F146~$=28.19$ for this input mixture. At input F146~$=28$--28.5 the fraction linked fell from 47\% at 30--60~au to 14\% at 100--150~au. This test ends at linking (Appendix~\ref{app:catalogtests}).

The second search further restricted velocity. Among 57 artificial objects at F146~$=28.1$--28.7 moving at 0.50--0.70~\ash, 38 passed the initial cuts and only three passed the velocity cut. The combined catalog therefore needs a model for both searches and their overlap before a decline in counts can be interpreted as a turnover.

\section{Brightness, inclination and survey sensitivity}\label{sec:discussion}

\subsection{The F146 brightness distribution}\label{sec:lf}

\begin{figure*}[!t]
\centering
\includegraphics[width=.99\textwidth]{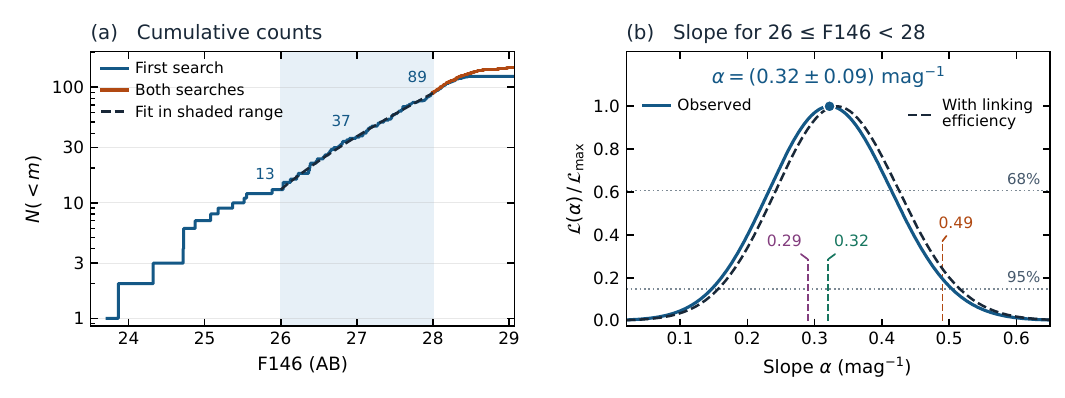}
\caption{(a) Cumulative F146 counts for 148 candidates. The dashed curve integrates the fitted law from the 13 objects brighter than the shaded interval. (b) Likelihood of the 76 individual magnitudes in that interval at each slope, divided by the maximum for each curve. The dot marks the observed best fit. The dashed curve accounts for linking efficiency. Horizontal lines mark nominal 68\% and 95\% confidence thresholds. Colored markers show literature slopes (Section~\ref{sec:lf}).}\label{fig:counts}
\end{figure*}

We find 13, 37 and 89 candidates brighter than F146 magnitudes 26, 27 and 28, respectively (Figure~\ref{fig:counts}a). Since cumulative counts share objects, we fit $dN/dm\propto10^{\alpha m}$ to the 76 individual first-search magnitudes at $26\leq m<28$. Here $m$ is the measured F146 AB magnitude. This interval starts at the bright limit of the injection tests and ends where linking efficiency begins to fall rapidly.

The counts increase by a factor of 2.10 per magnitude ($\alpha=0.322^{+0.092}_{-0.090}$~mag$^{-1}$, nominal 95\% interval 0.147--0.504). Figure~\ref{fig:counts}b compares the likelihood of the observed magnitudes at each trial slope with its maximum. A flat distribution is disfavored ($p=0.00028$). The data are consistent with a single slope over these two magnitudes ($p=0.74$, Appendix~\ref{app:counttest}).

Our slope agrees with the faint $R$-band slopes of 0.32 \citep[][Table~3]{Bernstein04} and $0.29\pm0.06$ \citep{Fuentes10} and with 0.29 for the combined \textit{JWST} sample \citep[][Table~3]{Eduardo26}. The DEEP faint slope of $0.49^{+0.04}_{-0.05}$ for a broken power law in apparent $r$ magnitude lies near our upper 95\% limit \citep[][Table~3]{Napier24}. Rolling and tapered laws also fit DEEP.

Accounting for linking efficiency gives $\alpha=0.333$, or 0.347 with illustrative photometric bias and scatter. Extending the fit to 28.5 yields 0.25, 0.49 and 0.41 for the raw counts and the two response models. This sensitivity precludes a measurement of a turnover.

The 153 candidates in 0.268~deg$^2$ give a raw density of 571~deg$^{-2}$. The 89 candidates brighter than F146~$=28$ give $332\pm35$~deg$^{-2}$, in agreement with $320\pm80$~deg$^{-2}$ from the 16 TNOs brighter than F150W2~$=28$ that \citet{Eduardo26} detected in at least two epochs over 0.05~deg$^2$, excluding the targeted 2015~GK$_{56}$. We use nominal survey areas and Poisson errors without correcting for color or completeness.

\citet[][their Table~1 and Figure~16]{Eduardo26} identified JPB24 (F150W2~$=28.79\pm0.07$) as their faintest secure detection and excluded JPB03 ($29.34\pm0.12$~mag) from the luminosity function because its detection was uncertain.

Using HST photometry of 13 objects from the survey of \citet{Eduardo26}, \citet{Morgan26} found a narrower optical--infrared color range for cold classicals than for excited TNOs. Combining several surveys, \citet{Bernstein26} found that the slope for cold classicals varies with absolute magnitude over $5<H_r<13$. Our F146 slope covers a two-magnitude interval in apparent brightness for a sample without dynamical classifications.

\subsection{Inclination as a function of brightness}\label{sec:imag}\label{sec:inc}

We tested inclinations above and below each threshold $I$ for the 102 tracks with at least four positions (Table~\ref{tab:inclination}, Appendix~\ref{app:orbit}). Of the 76 objects in the slope fit, 13 require $i<5^\circ$, 16 require $i>5^\circ$ and 47 allow both. Only 12 of 59 fainter tracks qualify. Across all 102 tracks, 20 low- and 18 high-inclination classifications persist under all three error models (Appendix~\ref{app:counttest}).

Among first-search candidates the median absolute rate in ecliptic latitude, $|\dot{\beta}|$, rises from 0.034 to 0.056 to 0.060~\ash\ for $m<27$, $27\leq m<28$ and $m\geq28$, respectively. The correlation weakens over the fitted interval or when both searches are combined. Distance, orbital phase and observer motion also affect this rate. We cannot establish whether the excited population dominates at faint magnitudes as in the optical sample of \citet{Trilling10}. As for Neptunian Trojans \citep{Lin21}, inferring the population mix requires modeling latitude coverage and depth.

\begin{table}[!t]
\centering
\caption{Inclination constraints in the ecliptic field\label{tab:inclination}}
\footnotesize
\setlength{\tabcolsep}{4pt}
\begin{tabular}{@{}lrrrrr@{}}
\hline\hline
{F146 (AB)} & {$I$} & {$i<I$} & {$i>I$} & {Either} & {Untested}\\
\hline
$<26$ & $5^\circ$ & 10 & 0 & 3 & 0\\
$26$--$27$ & $5^\circ$ & 8 & 5 & 11 & 0\\
$27$--$28$ & $5^\circ$ & 5 & 11 & 36 & 0\\
$\geq28$ & $5^\circ$ & 1 & 3 & 8 & 47\\
Missing & $5^\circ$ & 0 & 0 & 1 & 4\\
\hline
All & $5^\circ$ & 24 & 19 & 59 & 51\\
All & $10^\circ$ & 38 & 9 & 55 & 51\\
All & $20^\circ$ & 45 & 0 & 57 & 51\\
All & $30^\circ$ & 48 & 0 & 54 & 51\\
All & $90^\circ$ & 57 & 0 & 45 & 51\\
\hline
\end{tabular}\par
\smallskip
\begin{minipage}{\columnwidth}
\footnotesize
Magnitude bins include the lower endpoint. A track requires $i<I$ or $i>I$ if the opposite restriction gives $\dc>3.84$. Either means both sides fit. Untested tracks have fewer than four positions.
\end{minipage}
\end{table}

\subsection{The effect of the ecliptic pointing}\label{sec:point}

\begin{figure*}[!t]
\centering
\includegraphics[width=.87\textwidth]{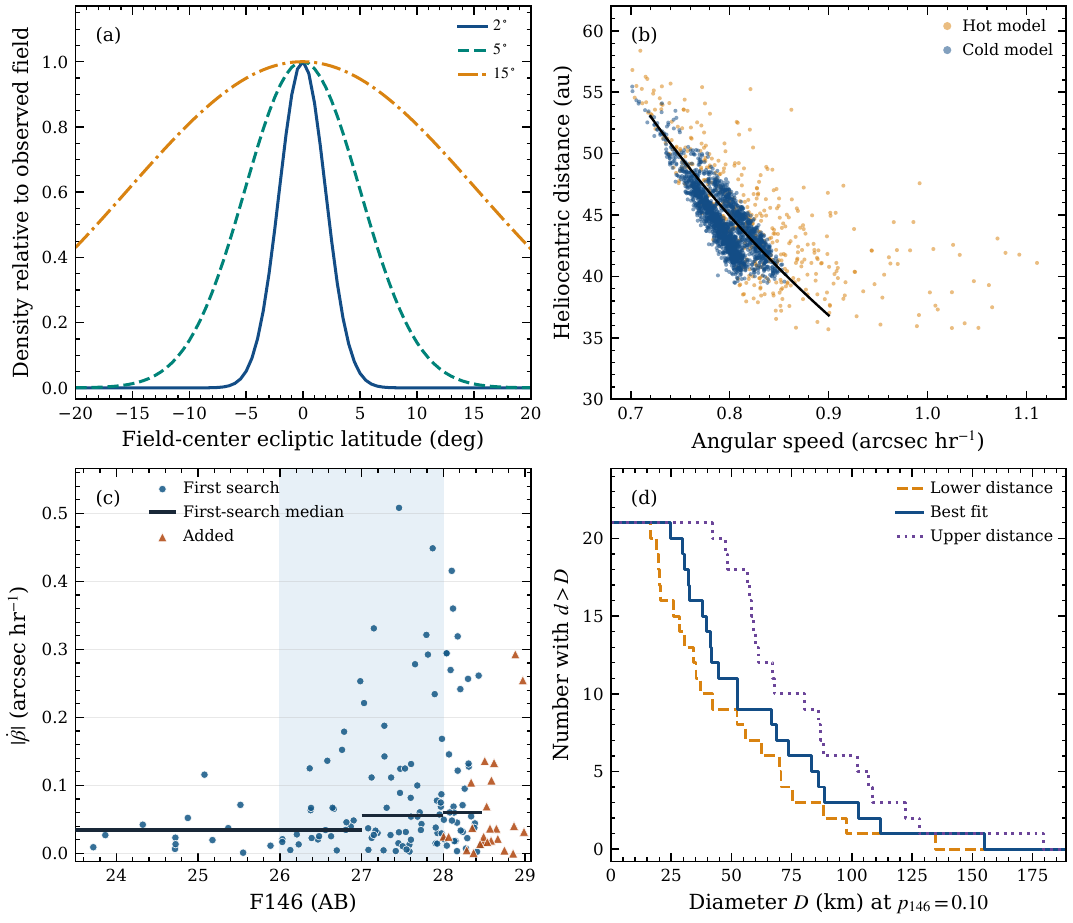}
\caption{(a) Model surface density at 40~au relative to this pointing for three inclination widths $\sigma_i$. (b) OSSOS++ classical orbits projected into the field. Each point denotes one orbit. The line fits all sampled orientations of the cold component. (c) Absolute rate in ecliptic latitude with first-search medians (black segments). Shading marks the slope fit interval. (d) Cumulative diameters of the 21 candidates confined to $30<r\leq60$~au. Dashed and dotted curves use the lower and upper distance limits at fixed brightness and albedo.}\label{fig:selection}
\end{figure*}

Inclined orbits cross the ecliptic only near their nodes \citep{Brown01}. At 40~au our pointing intercepts 7.31 times as many objects from a population with inclination width $2^\circ$ as from an equally numerous population with width $15^\circ$ (Figure~\ref{fig:selection}a). Moving the field to $\pm5^\circ$ latitude reduces the respective surface densities to 4.8\% and 94.8\% of their original values.

In the OSSOS++ classical belt model \citep{Petit11,Bannister18,Kavelaars21,Petit23}, orbits with $i<5^\circ$ account for 32.3\% of the input sample and 77.6\% of intersections with the detectors before any magnitude cut (Appendix~\ref{app:projection}). The model's cold components contribute 39.9\% and 81.7\%, respectively. They include the kernel near $a=44$~au, a possible signature of a jump in Neptune's orbit \citep{Nesvorny15b}. Neither low inclination nor an instantaneous distance near 44~au establishes kernel membership.

For artificial objects at 30--60~au and F146~$=26$--28, the first search linked 99.2\% below $5^\circ$ and 97.7\% at higher inclinations. The second search's velocity cut alone accepts 99.35\% and 81.3\% of the respective OSSOS++ intersections. Neither test measures the chance of obtaining enough precise positions to constrain $i$.

\subsection{A distance scale from apparent motion}\label{sec:rate}

Following \citet{Napier24}, we fitted distance against inverse angular speed for the projected cold population (Figure~\ref{fig:selection}b). Before observational noise, median absolute errors on independent orbits were 1.01~au for the cold component and 2.46~au for the hot component (Appendix~\ref{app:projection}).

Of 46 candidates with $\snk\geq5$, 29 fall in the central 95\% of projected cold-component speeds (0.752--0.847~\ash). For 24 the speed estimate lies within the fitted interval. The median absolute discrepancy is 3.93~au. The two estimates share the same motions and cannot establish membership. The rate of \poh\ lies outside the calibration. Candidates at the same magnitude span a broad range of latitude rates (Figure~\ref{fig:selection}c).

At F146~$=27$ and 28, weighting by model speeds gives recovery fractions of 97.0\% and 55.3\%, respectively. Requiring $5\sigma$ curvature reduces these to 60.8\% and 0.82\%.

\subsection{Brightness and diameter estimates}

The flux of \poh\ is consistent with a constant in each filter, whereas ROMAN-1083E-102 and 103 show excess scatter in F106 and F158 (Appendix~\ref{app:diam}). Partial light curves can constrain amplitudes \citep{Trilling06,Strauss24}. In DES, cold classicals varied more than hot classicals at $6<H_r<8.2$ \citep{Bernardinelli23}. Our sequential filters sample different rotational phases.

At 64.19~au, the F146 magnitude of \poh\ ($25.886\pm0.019$) implies a diameter of 106~km for geometric albedo $p_{146}=0.10$ and negligible phase correction. Distance uncertainty alone permits 69--181~km.

For the 21 objects confined to $30<r\leq60$~au, the same assumptions give diameters of 24.9--155.2~km (median 52.5~km, Figure~\ref{fig:selection}d). Ten best fits fall below 50~km, but only three remain below that threshold at their upper distance limits. Adopting $p_{146}=0.04$ or 0.25 changes the median to 83.0 or 33.2~km.

At F146~$=28$ and $p_{146}=0.10$, diameters of 15.4, 34.8 and 62.0~km give the same brightness at 40, 60 and 80~au. The smallest nominal diameter among the 46 significant curvature detections is 6.3~km for J201401.93$-$194814.8. Its best fit of 24.95~au (18.35--39.20~au) leaves its trans-Neptunian status uncertain.

Stellar occultations probe smaller bodies. Two OASES telescopes recorded a candidate event consistent with a 1.3~km radius at $33^{+17}_{-3}$~au for a circular orbit \citep{Arimatsu19}. Assuming 40~au gives $\sim6\times10^5$~deg$^{-2}$ above 1.2~km in radius, but one event cannot resolve the radial distribution.

At fixed distance, phase and albedo, $dN/dD\propto D^{-q_{\rm s}}$ in diameter $D$ gives $q_{\rm s}=1+5\alpha$ \citep{Bernstein04}. Our slope implies $q_{\rm s}=2.61^{+0.46}_{-0.45}$, compared with 2.60 for \citet{Bernstein04}, 2.45 for HST and \textit{JWST} \citep{Fuentes10,Eduardo26} and 3.45 for the faint DEEP branch \citep{Napier24}. Below a break near 62~km at 6\% albedo, \citet{Fraser09} found a poorly constrained slope of 1.9.

An intrinsic size distribution requires selection in both brightness and distance \citep{Fraser14}. In DES, a common rolling absolute-magnitude distribution fit both color populations at $5.5<H_r<8.2$ \citep{Bernardinelli25}. Converting counts to mass also requires assumptions about density and albedo \citep{Bernstein26}. The optical colors and near-infrared spectra of TNOs and Neptunian Trojans vary within each population \citep{Terai18,Lin19,Bolin23NT,Markwardt23,Markwardt25,Lin26}. These variations enter any conversion between optical and F146 counts.

\subsection{The fraction of faint objects beyond 60 au}\label{sec:faint60}

At fixed size, albedo and phase function, moving an object from 40 to 80~au reduces its flux by a factor of about 16 and halves its angular acceleration. Selecting strong curvature favors nearer objects. Selecting the largest distances from inverted parallaxes favors noise, especially for three-position tracks.

The Subaru excess at $r\gtrsim70$~au \citep{Fraser24} remains difficult to test. \citet{Eduardo26} scaled it to their \textit{JWST} survey and expected roughly one detection near 80~au; they list one uncertain detection at 81.7~au with F150W2~$=28.97$. From the absence of distant objects in their HST search, \citet{Bernstein04} concluded that any population near 60~au has less mass in objects of 40~km or larger than the classical belt. Of our well-sampled tracks, 43 still allow such distances. In the independent search, 18.9\% of recovered artificial objects at 70~au exclude $r\leq60$~au across all input magnitudes (Table~\ref{tab:eff}). At F146~$=28$ we recovered 224 of 400 objects at 70~au, but only eight had lower limits beyond 60~au.

\begin{figure}[!t]
\centering
\includegraphics[width=.97\columnwidth]{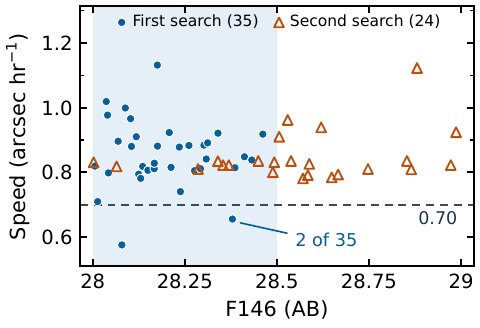}
\caption{Angular speeds of the 59 faintest candidates. Of the 35 first-search objects in the shaded interval, two fall below 0.70~\ash. The second search selected motions close to those already detected.}\label{fig:faint60}
\end{figure}

Only two of the 35 first-search candidates with $28\leq\mathrm{F146}<28.5$ move slower than 0.70~\ash\ (Figure~\ref{fig:faint60}). Both allow $r<60$~au. We exclude the 24 additions with F146 measurements because the second search selected velocities already present in the first (Section~\ref{sec:bright}).

We used 33,582 artificial tracks to predict how often a distant detection would move this slowly. With uniform counts per logarithmic distance interval on each side of 60~au out to 100~au, 94.4\% of detections beyond 60~au fall below the speed threshold. Assigning both slow objects to that population limits its share of detections to 17.9\% at 95\% confidence (Table~\ref{tab:faint60}).

Correcting for missed links raises this limit to 22.4\% of the modeled population in the field. The bound weakens most when the model permits distant objects to concentrate at radii where linking is inefficient. By contrast, changing $\alpha$ from 0.29 to 0.49 shifts the reference limit by only 0.3 percentage points. The limits assume fixed orbits and efficiencies within each distance bin (Appendix~\ref{app:faint60}) and do not apply at F146~$\geq28.5$.

Cadence limits the range of detectable motions, as in twilight searches interior to Earth's orbit \citep{Bolin22,Bolin23,Bolin25}. A joint analysis would project trial orbits through both searches, retaining weak curvature measurements and modeling the velocity cut separately \citep{Napier21,Bernardinelli24,Napier24}.

\subsection{Depth and yield of full-visit stacks}\label{sec:stackyield}

\begin{table}[!t]
\centering
\caption{Upper limits on the fraction beyond 60~au\label{tab:faint60}}
\footnotesize
\setlength{\tabcolsep}{4.5pt}
\begin{tabular}{@{}llrr@{}}
\hline\hline
{Sample} & {Radial weights} & {$R_{\max}$ (au)} & {95\% limit (\%)}\\
\hline
Detections & Log-uniform & 100 & 17.9\\
Field & Log-uniform & 100 & 22.4\\
Field & Log-uniform & 150 & 26.4\\
Field & Free & 100 & 26.8\\
Field & Free & 150 & 41.3\\
\hline
\end{tabular}\par
\smallskip
\begin{minipage}{\columnwidth}
\footnotesize
Two of 35 first-search candidates at $28\leq\mathrm{F146}<28.5$ move slower than 0.70~\ash. Field limits correct for missed objects. The models span 30~au to $R_{\max}$, with $dN/dr\propto1/r$ on each side of 60~au or free distance-bin weights. The one-sided limits include counting uncertainty alone, with the orbits and survey response fixed within each bin (Appendix~\ref{app:faint60}).
\end{minipage}
\end{table}

The second search combined all 120 exposures in three filters and reached 50\% recovery at F146~$=28.55$ before the velocity cut and 28.11 after it for the injected motions (Appendix~\ref{app:catalogtests}). At 40\% recovery the corresponding limits were F146~$=28.62$ and 28.46. The combined \textit{JWST} sample reached 40\% efficiency at F150W2~$=28.8$ \citep[][Section~10]{Eduardo26}. The passbands and motion selections differ. The independent \rst\ search through the distance fit reached 50\% at 28.02 (Section~\ref{sec:depth}). At 28.55, the corresponding diameters for $p_{146}=0.10$ are 12, 27, 48 and 75~km at 40, 60, 80 and 100~au, respectively.

Extrapolating the counts beyond F146~$=28$ gives about 145 candidates per comparable 0.268~deg$^2$ ecliptic field before the velocity cut, including 57 at F146~$\geq28$. This total includes previously detected objects and agrees with the 148 candidates with F146 photometry in our catalog, 59 of them at F146~$\geq28$. Varying $\alpha$ from 0.29 to 0.49 gives 138--176 candidates for one visit. Combining four such visits along the correct trajectories could yield about 260 candidates, or 240--400 over the same range of slopes, and reach F146~$=29.30$ (8.5~km at 40~au). Crowding, incomplete coverage and trajectory errors can reduce these gains. The yield depends on ecliptic latitude. For comparison, \citet{Gould14} forecast roughly 5,000 KBOs over 17~deg$^2$ for an earlier microlensing survey design.

\subsection{Effect of the observing span}\label{sec:cadence}

For 81 tracks, extending the median span from 7.53 to 13.29~hr at fixed sample size improved inverse-range precision by a median factor of 3.43 (Equation~(\ref{eq:sag})). Adding the remaining positions gained another factor of 1.13. The number of $5\sigma$ detections rose from 11 to 40 and then 46.

For simulated objects at F146~$=25.9$ and 60~au, extending the arc from 13.77 to 48~hr reduced the fractional scatter in inverse range from 12.8\% to 0.84\% (Table~\ref{tab:cadence}). At 65~au, fitting independent filter offsets reduced the fraction excluding 60~au after 48~hr from 100\% to 27.2\% (Appendix~\ref{app:cadence}).

\begin{table}[!t]
\centering
\caption{Simulated cadence tests at F146~$=25.9$\label{tab:cadence}}
\footnotesize
\setlength{\tabcolsep}{4.8pt}
\begin{tabular}{@{}rrcccc@{}}
\hline\hline
{Span} & {$N$} & \multicolumn{2}{c}{Scatter at 60~au (\%)} & \multicolumn{2}{c}{Test at 65~au (\%)}\\
{(hr)} & {} & {Corr.} & {Free} & {Corr.} & {Free}\\
\hline
5.94 & 49 & 97.2 & 98.6 & 0.0 & 0.0\\
7.92 & 72 & 44.4 & 53.9 & 1.7 & 0.0\\
11.96 & 99 & 17.5 & 40.1 & 6.6 & 2.3\\
13.77 & 120 & 12.8 & 24.3 & 9.2 & 5.2\\
24.00 & 120 & 3.73 & 12.7 & 56.0 & 9.3\\
48.00 & 120 & 0.84 & 5.94 & 100.0 & 27.2\\
\hline
\end{tabular}\par
\smallskip
\begin{minipage}{\columnwidth}
\footnotesize
We fitted known positions in $N$ exposures using Equation~(\ref{eq:cov}) (Corr.) or independent filter offsets (Free). Scatter is the standard deviation of the fitted inverse range relative to its input value. The test gives the percentage of 4,096 fits with $\hat\kappa>0$ and $\hat\kappa+1.96\sigma_\kappa<\kappa_{60}$, where $\kappa_{60}$ is the inverse range at 60~au. We truncated the 13.77~hr visit for shorter spans and lengthened the two filter gaps equally for longer spans.
\end{minipage}
\end{table}

\subsection{Recovery at another epoch}\label{sec:future}

We searched Subaru, DECam and CFHT images along 141 trial orbits for \poh\ (Appendix~\ref{app:archive}). Common coverage restricted the trials to $r=72.94$--75.75~au and $q\geq30$~au, missing the best-fitting distance. Only 65 retained at least half the available weight on all nine nights. The maximum combined S/N at a predicted center was 2.66. We obtained no additional astrometry.

A simulated second epoch with 10~mas precision per coordinate tightly constrains distance. For a trial orbit with $r=65$~au and $v_r=0$, one position after 30 days gives $r=64.922$--65.078~au at the original epoch (Table~\ref{tab:return}). None of the 35 single returns bounds $a$ from above.

Using positions after both 30 and 365 days gives $a=76.52$--77.91~au and $q=63.2$--65.0~au in this example. Six of seven trial orbits and 78 of 84 noise realizations yield finite upper limits on $a$. The orbit with $r=65$~au and $v_r=-3$~\kmsu\ still admits nearly parabolic motion.

\section{Distances in the High-Latitude Wide-Area Survey}\label{sec:wide}

\subsection{Distances and inclinations of 250 detections}

We searched one field of the \rst\ High-Latitude Wide-Area Survey (\href{https://www.stsci.edu/roman-program-info/program/?program=1400}{program~1400}, PI Thomas Barclay), centered near $\alpha=35\fdg6$, $\delta=-4\fdg9$, in 20,076 detector images from 1,152 exposures of 294~s in F087, F106, F129, F146 and F213, taken from 2026 December 23 to 27. With SkyDiff\footnote{\url{https://github.com/boom-astro/skydiff}}, a Rust implementation of image subtraction in Fourier space \citep{Hu22}, we subtracted from each image the combined light of typically 4 to 10 others of the same sky, taken at least one hour earlier or later. We kept positive, point-like detections above $5\sigma$ that have no counterpart in the subtracted images, and removed positions with a second detection within $0\farcs6$ more than 1.9~hr apart. For each trial inverse distance between 1/150 and 1/28~au$^{-1}$, in steps of $5\times10^{-4}$~au$^{-1}$, we removed the parallax caused by the motion of \rst\ and linked the remaining positions along straight lines at up to 1.25 times the circular orbital speed; each link starts from two pairs of detections, with 3 to 17~minutes between the two detections of a pair and at least 4.8~hr between the pairs.

\begin{deluxetable}{rcrr}
\tabletypesize{\footnotesize}
\setlength{\tabcolsep}{3.5pt}
\tablecaption{Simulated returns to \poh\label{tab:return}}
\tablehead{\colhead{Delay} & \colhead{Elong.} & \colhead{$r$} & \colhead{$a$}\\
\colhead{(days)} & \colhead{(deg)} & \colhead{(au)} & \colhead{(au)}}
\startdata
1 & 113 & 61.35--69.00 & $\geq66.1$\\
7 & 107 & 64.61--65.40 & $\geq75.9$\\
30 & 84 & 64.922--65.078 & $\geq76.4$\\
90 & 23 & 64.86--65.14 & $\geq76.2$\\
365 & 114 & 64.70--65.29 & $\geq76.3$\\
30 and 365 & 84, 114 & 64.927--65.073 & 76.52--77.91
\enddata
\tablecomments{Nominal 95\% intervals at the initial epoch for the example with $r=65$~au, $v_r=0$ and $a=76.62$~au. Each hypothetical return contributes a position at the predicted coordinates with 10~mas uncertainty per axis. Elongations refer to the original field center.}
\end{deluxetable}

We then fitted position, motion and inverse distance together and kept links with (i) at least six detections on at least three visits, (ii) detections within $0\farcs1$ of the line, (iii) $\chi^2$ per degree of freedom below 3.5, and (iv) a fitted speed of 0.5 to 1.6 times circular. Two runs with different limits on the stellar fit gave 256 links; in calibrated images where the search had no detection, 250 of them appear with S/N above 5 and at least half the expected value. The same search with the parallax reversed, where no real object can lie, leaves no link after these cuts. The 250 objects have a median of 15 detections, and the area with at least six images on three visits is 10.9~deg$^2$. Three are known: 2015~TP$_{362}$, 2017~RZ$_{137}$ and 2025~VG$_{39}$; our distances agree with JPL Horizons to within 0.1~au.

We measured the efficiency of the linking by adding to the lists the detections of 3,000 simulated objects with equal AB magnitudes in all filters, using the measured depth of each image and removing 10\% of the detections at random. Among objects covered by at least 15 images, cut (i) keeps 50\% at F146~$\simeq26.9$ for distances of 30 to 80~au and at F146~$\simeq26.7$ for 80 to 145~au; at F146~$=24.5$ to 26.25 it keeps 99\% and 90\%, respectively, and at F146~$=27.0$ to 27.5 it keeps 5\% and 2\%. Objects much fainter than F146~$=27$ are beyond the reach of this search at every distance. These efficiencies leave out blending with stars and galaxies and any loss during the image subtraction.

We keep the tracks in Orcus, a platform that combines the BOOM alert broker \citep{JegouduLaz26} with SkyPortal \citep{vanderWalt19,Coughlin23}, and used tracks RM000410--RM000659 from its December 30 export. The median arc spans 4.42 days.

\begin{figure*}[!t]
\centering
\includegraphics[width=.865\textwidth]{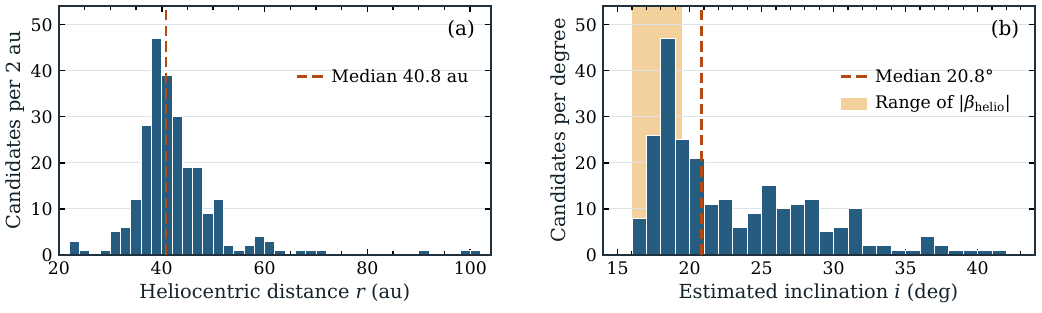}
\caption{Program 1400 distributions for 250 candidates assuming zero heliocentric radial velocity. Dashed lines mark the medians of (a) distance and (b) inclination. Shading gives the range of geometric lower limits $|\beta_{\rm helio}|$. Table~\ref{tab:wide} compares the ten largest catalog distances with our image fits.}\label{fig:wide}
\end{figure*}

Assuming zero heliocentric radial velocity, our catalog gives a median $r=40.8$~au (interquartile range 38.2--45.5~au, Figure~\ref{fig:wide}). Five objects lie below 30~au, 214 at 30--50~au, 21 at 50--60~au and ten beyond 60~au.

Under the same assumption the median inclination is $20\fdg8$ (interquartile range $18\fdg6$--$26\fdg8$), with 32 estimates above $30^\circ$ (Appendix~\ref{app:wide}). The heliocentric latitudes impose $i\geq|\beta_{\rm helio}|$, with minima of $16\fdg0$--$19\fdg5$. The field misses the low-inclination component of program 1083. We keep the surveys separate because their fields, cadences and selection criteria differ.

\subsection{Remeasuring the ten candidates with catalog distances beyond 60 au}\label{sec:widestack}

\begin{figure*}[!t]
\centering
\includegraphics[width=.87\textwidth]{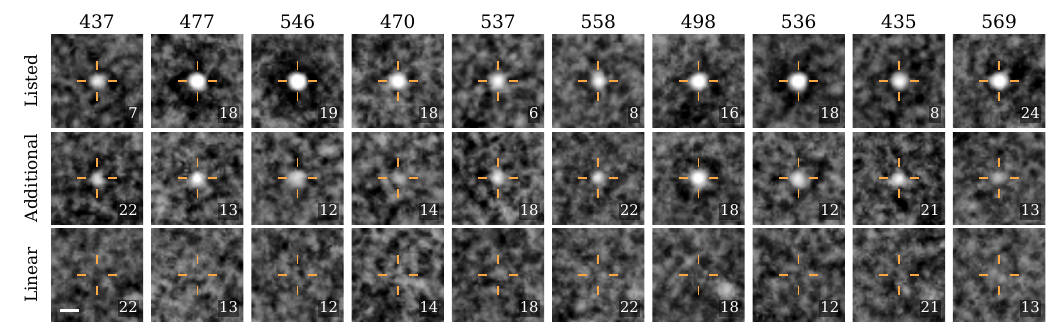}
\caption{Program 1400 stacks in Table~\ref{tab:wide} order. Column labels omit RM000. Top, exposures with Orcus detections. Middle, additional exposures. Both use trajectories fitted to the listed positions before remeasurement. Bottom, the additional exposures shifted along straight lines. Tick marks indicate predicted centers. Numbers count inputs before astrometric cuts. Each panel spans $2\farcs48$ with north up and east left. The bar is $0\farcs5$. All panels use the same inverse hyperbolic sine stretch in units of the local control scatter.}\label{fig:widestack}
\end{figure*}

Like the four-year DES search \citep{Bernardinelli20}, we tested candidate orbits by stacking images without catalog detections. For the ten tracks with catalog $r>60$~au, we predicted positions from 142 detections and stacked the 165 additional exposures. All ten central signals exceeded every offset control (Figure~\ref{fig:widestack}). The median contrast fell from 10.94 to 0.41 for straight-line shifts. Some images may have contributed to discovery.

We remeasured 141 listed and 85 additional exposures, obtaining 92 positions from short sequences within each filter (Appendix~\ref{app:wide}). We fitted only the new positions, allowing all bound velocities. The median absolute difference from the catalog was 0.37~au. The largest was 1.31~au for RM000558 (Table~\ref{tab:wide}). For every track, adding exposures narrowed the interval relative to remeasuring the listed images alone.

\begin{deluxetable*}{lccccccccrr}
\tabletypesize{\footnotesize}
\setlength{\tabcolsep}{3.2pt}
\renewcommand{\arraystretch}{1.22}
\tablecaption{Distances, absolute magnitudes and diameters of the ten program 1400 candidates with catalog $r>60$~au\label{tab:wide}}
\tablehead{\colhead{Track} & \colhead{F146} & \colhead{Listed} & \colhead{Used (extra)} & \colhead{Groups} & \colhead{Catalog} & \colhead{This work} & \colhead{Nominal 95\%} & \colhead{Larger errors, 95\%} & \colhead{$H_{146}(\alpha)$} & \colhead{$d$}\\
\colhead{} & \colhead{(AB)} & \colhead{} & \colhead{} & \colhead{} & \colhead{(au)} & \colhead{(au)} & \colhead{(au)} & \colhead{(au)} & \colhead{(AB)} & \colhead{(km)}}
\startdata
RM000437 & 26.9 & 7 & 22 (15) & 9 & $100.1\pm1.9$ & $99.79_{-1.27}^{+1.41}$ & 97.34--102.52 & 94.96--105.27 & 6.92 & 160 \\
RM000477 & 26.1 & 18 & 22 (5) & 9 & $98.4\pm0.6$ & $98.84_{-1.09}^{+1.03}$ & 96.79--100.87 & 94.48--103.55 & 6.16 & 227 \\
RM000546 & 25.4 & 19 & 25 (6) & 10 & $90.3\pm0.4$ & $90.74_{-0.74}^{+0.73}$ & 89.24--92.19 & 87.84--93.81 & 5.83 & 264 \\
RM000470 & 26.3 & 18 & 22 (4) & 9 & $70.9\pm0.3$ & $71.10_{-0.64}^{+0.53}$ & 69.93--72.15 & 68.83--73.38 & 7.79 & 107 \\
RM000537 & 26.7 & 6 & 16 (10) & 8 & $68.3\pm1.3$ & $69.25_{-0.76}^{+0.80}$ & 67.77--70.90 & 66.57--72.01 & 8.31 & 84 \\
RM000558 & 26.7 & 8 & 21 (13) & 8 & $66.1\pm0.6$ & $67.41_{-0.57}^{+0.57}$ & 66.25--68.55 & 65.16--69.35 & 8.43 & 80 \\
RM000498 & 26.0 & 16 & 25 (9) & 9 & $63.4\pm0.3$ & $63.64_{-0.50}^{+0.41}$ & 62.72--64.45 & 61.73--65.40 & 7.98 & 98 \\
RM000536 & 25.6 & 18 & 24 (6) & 12 & $61.9\pm0.6$ & $62.18_{-0.34}^{+0.35}$ & 61.48--62.87 & 60.83--63.57 & 7.68 & 113 \\
RM000435 & 26.4 & 8 & 22 (14) & 9 & $60.9\pm0.4$ & $60.44_{-0.44}^{+0.47}$ & 59.58--61.43 & 58.59--62.37 & 8.60 & 74 \\
RM000569 & 26.1 & 24 & 27 (3) & 9 & $60.6\pm0.2$ & $60.34_{-0.40}^{+0.34}$ & 59.55--61.02 & 58.81--61.57 & 8.31 & 84
\enddata
\tablecomments{The Listed and Used columns give the numbers of Orcus detections and accepted images, respectively. Parentheses give the number of additional images. Each group yields one position. Catalog distances assume zero radial velocity and have no specified confidence level. Our mid-arc errors correspond to $\dc=1$ and both intervals to $\dc\leq3.84$ (Appendix~\ref{app:wide}). We use the mean F146 magnitudes and our fitted distances to estimate absolute magnitudes $H_{146}(\alpha)$ and diameters $d$ at $p_{146}=0.10$, neglecting the phase correction (Appendix~\ref{app:diam}). The electronic table includes separate fits to listed and additional images.}
\end{deluxetable*}

Eight nominal 95\% lower limits stay above 60~au under larger systematic errors or omission of any one date or filter. For RM000536, the nominal lower endpoint is 61.48~au and the lowest in the omission tests is 60.35~au. RM000435 and RM000569 straddle 60~au. Selection by catalog distance prevents interpreting eight of ten as a population fraction.

We reported the 92 new positions to the Minor Planet Center on 2026 December 30, where they await review. The center flagged the 12 positions of RM000536 as near-duplicates of positions already on file, so another group may have reported this object independently.

\subsection{Three candidates near 90--100 au}\label{sec:three}

\begin{figure*}[!t]
\centering
\includegraphics[width=.84\textwidth]{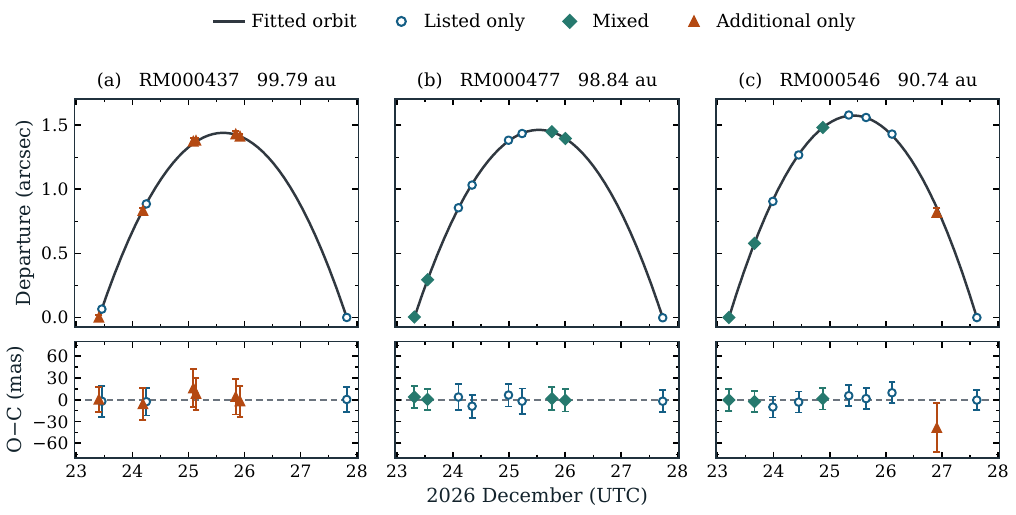}
\caption{Curvature of the three most distant program 1400 candidates. Upper panels show departures from the straight line between the first and last fitted directions, projected along the model's displacement from that line at mid-arc. Curves show the fitted trajectories. Lower panels give observed minus calculated positions along the same axes. Circles denote groups consisting only of images with listed detections, diamonds a mixture, and triangles additional images alone. Bars show projected $1\sigma$ measurement errors. Some symbols overlap.}\label{fig:three}
\end{figure*}

RM000437, RM000477 and RM000546 lie at 99.79, 98.84 and 90.74~au, respectively. Their fitted midpoint departures from uniform motion are 1.44, 1.46 and 1.58~arcsec (Figure~\ref{fig:three}). All three are brighter than F146~$=27$.

For RM000437, 15 additional F087, F106 and F129 images supply six of nine positions. Four bracket the maximum displacement on December 25. The nominal 95\% interval narrows from 94.38--106.40~au with F146 alone to 97.34--102.52~au with all four filters. A distance of 100~au fits with $\dc=0.026$.

At $p_{146}=0.10$ the eight candidates beyond 60~au span 80--264~km in diameter (median 110~km). For the three most distant, the nominal 95\% distance intervals change each diameter by less than 6\%. The assumed albedo has a larger effect. For RM000437, $p_{146}=0.25$ to 0.04 gives 101--253~km (Table~\ref{tab:sizes}).

\section{Conclusions}

The number of candidates per magnitude roughly doubles from F146~$=26$ to 28 ($\alpha=0.32\pm0.09$~mag$^{-1}$), consistent with optical and \textit{JWST} slopes (Section~\ref{sec:lf}). For objects brighter than 28~AB, we find $332\pm35$ candidates per square degree in F146, compared with $320\pm80$ in F150W2 \citep{Eduardo26}. At 40\% recovery, \rst\ reaches F146~$=28.62$ before motion selection and \textit{JWST} reaches F150W2~$=28.8$. We detect 59 candidates at F146~$\geq28$, but declining completeness leaves any turnover unresolved.

For the 21 ecliptic candidates whose nominal 95\% distance intervals lie within 30--60~au, a geometric albedo of 0.10 gives diameters of 25--155~km (median 53~km). Ten have best-fit diameters below 50~km. Three remain below 50~km even at their upper distance limits.

No ecliptic candidate requires a distance beyond 60~au. Both 40 and 80~au fit 48 of the 59 faintest tracks. At $28\leq\mathrm{F146}<28.5$, only two of 35 first-search candidates move slower than 0.70~\ash. These speeds limit the fraction beyond 60~au to 22.4\% at 95\% confidence if counts are uniform in log distance within 30--60 and 60--100~au. Allowing arbitrary weights in distance bins out to 150~au raises the limit to 41.3\%. The data do not establish an outer edge.

The multiday survey places eight brighter candidates beyond 60~au, including three at 91--100~au with estimated diameters of 160--264~km for $p_{146}=0.10$. Four ecliptic visits could reach F146~$=29.3$, or 8.5~km at 40~au for the same albedo. We predict about 260 candidates per field before motion selection, ranging from 240 to 400 as $\alpha$ varies from 0.29 to 0.49.

\begin{acknowledgments}
We thank Ricardo Pinho and Varun Mathur for making their candidate lists available. We used observations from the NASA \textit{Nancy Grace Roman Space Telescope}, supported by NASA's Science Mission Directorate. The Mikulski Archive for Space Telescopes (MAST) at the Space Telescope Science Institute provided programs 1083 (PI Christina Hedges) and 1400 (PI Thomas Barclay). The Association of Universities for Research in Astronomy, Inc.\ operates the institute for NASA under Roman contract NAS5-26555. We thank the Gaia mission and its Data Processing and Analysis Consortium for Gaia DR3 and the Jet Propulsion Laboratory for Horizons. We used archival Subaru, CFHT and Blanco observations and the Bura supercomputer at the University of Rijeka. We acknowledge the Minnesota Supercomputing Institute (MSI) at the University of Minnesota for providing resources that contributed to the research results reported within this paper. M.W.C. acknowledges support from the National Science Foundation with grant numbers PHY-2117997, PHY-2409481, and OAC-2609004.
\end{acknowledgments}

\begin{table}[!t]
\centering
\caption{Diameter sensitivity to distance and albedo\label{tab:sizes}}
\footnotesize
\setlength{\tabcolsep}{3.3pt}
\begin{tabular}{@{}lrrrcc@{}}
\hline\hline
{Object} & {$r$} & {$H_{146}(\alpha)$} & {$d$} & {Vary $r$} & {Vary $p_{146}$}\\
{} & {(au)} & {(AB)} & {(km)} & {(km)} & {(km)}\\
\hline
RM000437 & 99.8 & 6.92 & 160 & 153--169 & 101--253\\
RM000477 & 98.8 & 6.16 & 227 & 218--237 & 144--359\\
RM000546 & 90.7 & 5.83 & 264 & 256--273 & 167--418\\
RM000470 & 71.1 & 7.79 & 107 & 104--110 & 68--169\\
RM000537 & 69.2 & 8.31 & 84 & 81--89 & 53--134\\
RM000558 & 67.4 & 8.43 & 80 & 77--83 & 51--127\\
RM000498 & 63.6 & 7.98 & 98 & 96--101 & 62--156\\
RM000536 & 62.2 & 7.68 & 113 & 110--115 & 71--179\\
RM000435 & 60.4 & 8.60 & 74 & 72--76 & 47--117\\
RM000569 & 60.3 & 8.31 & 84 & 82--86 & 53--134\\
\poh & 64.2 & 7.83 & 106 & 69--181 & 67--167\\
\hline
\end{tabular}\par
\smallskip
\begin{minipage}{\columnwidth}
\footnotesize
The reference diameter uses the best-fitting distance and $p_{146}=0.10$. Column 5 varies distance over its nominal 95\% interval at fixed albedo. Column 6 varies albedo from 0.25 to 0.04 at fixed distance. Both hold the measured F146 magnitude fixed. The final row uses the two-body fit for \poh.
\end{minipage}
\end{table}

\noindent\textit{Data availability.} MAST provides the \rst\ images for programs 1083 and 1400. The electronic tables contain the program 1083 photometry, astrometry, angular rates, distance and inclination constraints, brightness counts, slope tests, artificial-source recoveries and limits on the fraction beyond 60~au. For program 1400 they give the 250 catalog distances and estimated inclinations, exposure lists, stack contrasts, new positions and covariances, centroid tests and ten distance comparisons. \citet{Pinho26} and \citet{Mathur26} describe the public comparison catalogs.

\noindent\textit{Use of AI tools.} At the University of Minnesota we used Claude Opus 5.6 (Anthropic) to write code for the two catalog searches of program 1083 and the search of program 1400, including SkyDiff, and Gemini 4 Neon (Google) to write code for the second search of program 1083. We also used Claude Opus 5.6 to draft the descriptions of these searches in Sections~\ref{sec:sample} and \ref{sec:wide} and shorter passages in Sections~\ref{sec:discussion} and \ref{sec:wide}, the abstract, the conclusions and the appendices, and to check numbers and references in the manuscript.

B.T.B. used OpenAI Codex to search the literature, retrieve archival data, and draft and edit the manuscript. Codex assisted with writing, testing and running code for astrometry, orbit fitting, injection and recovery experiments, and population analyses. It also helped prepare tables and figures from measurements, models and simulations. The authors take responsibility for the content of this paper.

\facilities{Roman (WFI), Subaru (HSC), Blanco (DECam), CFHT (MegaCam), Gaia}
\software{Astropy \citep{Astropy22}, NumPy \citep{Harris20}, SciPy \citep{Virtanen20}, Matplotlib \citep{Hunter07}, ERFA, SkyDiff (\url{https://github.com/boom-astro/skydiff}), JPL Horizons \citep{Giorgini96}}
\clearpage
\appendix
\renewcommand{\theHequation}{\thesection.\arabic{equation}}
\section{Observing log}\label{app:observations}

Table~\ref{tab:log} gives WFI14 midpoints for the 120 exposures in visits CAR-916.1--916.3. Each integrates for 294.10974~s within a 297.272~s header interval. The median cadence is 309.76~s with filter gaps of 1.90 and 1.81~hr. The Orion observations in the program title belong to CAR-916.5. The electronic index covers 2,160 products.

We measured the active area in the first F146 exposure by projecting 128 segments per edge of each $4088\times4088$ detector through its generalized world coordinate system and summing spherical triangle areas. WFI samples 0\farcs11~pixel$^{-1}$ across a nominal 0.281~deg$^2$ \citep{RomanWFI}.

\startlongtable
\begin{deluxetable}{rccccc}
\tabletypesize{\footnotesize}
\setlength{\tabcolsep}{6pt}
\tablecaption{UTC midpoints of the program 1083 ecliptic exposures\label{tab:log}}
\tablehead{\colhead{$j$} & \colhead{F146} & \colhead{F106} & \colhead{F106} & \colhead{F158} & \colhead{F158}\\
\colhead{} & \colhead{1--24} & \colhead{1--24} & \colhead{25--48} & \colhead{1--24} & \colhead{25--48}}
\startdata
1 & 16:22:57.127 & 20:15:24.752 & 22:19:19.050 & 02:06:21.964 & 04:10:16.262 \\
2 & 16:28:06.889 & 20:20:34.514 & 22:24:28.812 & 02:11:31.727 & 04:15:26.024 \\
3 & 16:33:16.651 & 20:25:44.277 & 22:29:38.574 & 02:16:41.489 & 04:20:35.787 \\
4 & 16:38:26.414 & 20:30:54.039 & 22:34:48.337 & 02:21:51.251 & 04:25:45.549 \\
5 & 16:43:36.176 & 20:36:03.801 & 22:39:58.099 & 02:27:01.014 & 04:30:55.312 \\
6 & 16:48:45.939 & 20:41:13.564 & 22:45:07.862 & 02:32:10.776 & 04:36:05.074 \\
7 & 16:53:55.701 & 20:46:23.326 & 22:50:17.624 & 02:37:20.539 & 04:41:14.837 \\
8 & 16:59:05.464 & 20:51:33.089 & 22:55:27.386 & 02:42:30.301 & 04:46:24.599 \\
9 & 17:04:15.226 & 20:56:42.851 & 23:00:37.149 & 02:47:40.064 & 04:51:34.361 \\
10 & 17:09:24.988 & 21:01:52.613 & 23:05:46.911 & 02:52:49.826 & 04:56:44.124 \\
11 & 17:14:34.751 & 21:07:02.376 & 23:10:56.674 & 02:57:59.588 & 05:01:53.886 \\
12 & 17:19:44.513 & 21:12:12.138 & 23:16:06.436 & 03:03:09.351 & 05:07:03.649 \\
13 & 17:24:54.276 & 21:17:21.901 & 23:21:16.198 & 03:08:19.113 & 05:12:13.411 \\
14 & 17:30:04.038 & 21:22:31.663 & 23:26:25.961 & 03:13:28.876 & 05:17:23.173 \\
15 & 17:35:13.800 & 21:27:41.425 & 23:31:35.723 & 03:18:38.638 & 05:22:32.936 \\
16 & 17:40:23.563 & 21:32:51.188 & 23:36:45.486 & 03:23:48.400 & 05:27:42.698 \\
17 & 17:45:33.325 & 21:38:00.950 & 23:41:55.248 & 03:28:58.163 & 05:32:52.461 \\
18 & 17:50:43.088 & 21:43:10.713 & 23:47:05.011 & 03:34:07.925 & 05:38:02.223 \\
19 & 17:55:52.850 & 21:48:20.475 & 23:52:14.773 & 03:39:17.688 & 05:43:11.985 \\
20 & 18:01:02.613 & 21:53:30.238 & 23:57:24.535 & 03:44:27.450 & 05:48:21.748 \\
21 & 18:06:12.375 & 21:58:40.000 & 00:02:34.298 & 03:49:37.212 & 05:53:31.510 \\
22 & 18:11:22.137 & 22:03:49.762 & 00:07:44.060 & 03:54:46.975 & 05:58:41.273 \\
23 & 18:16:31.900 & 22:08:59.525 & 00:12:53.823 & 03:59:56.737 & 06:03:51.035 \\
24 & 18:21:41.662 & 22:14:09.287 & 00:18:03.585 & 04:05:06.500 & 06:09:00.797
\enddata
\tablecomments{Read down successive columns. The UTC date changes from 2026 September 30 to October 1 after F106 exposure 44. Solar elongation decreased from $113\fdg97$ to $113\fdg41$.}
\end{deluxetable}

\section{Candidate astrometry and photometry}\label{app:cat}

Table~\ref{tab:cat} shows selected tracks. The electronic catalog gives all 153, including centroid spans, which can be shorter than the contributing exposures. Coordinates use the Gaia frame with right ascension errors projected eastward.

The electronic version of Table~\ref{tab:ast} gives 3,960 centroids with exposure ranges, UTC epochs, fluxes, positions and errors. We include residuals for 3,930 positions on tracks with at least three measurements and all 120 orbit-fit residuals for \poh. Individual fluxes and quality flags include frames without centroids.

Of the distant candidates, 126 appear in three filters and 27 in two. Their position angles span $228\fdg5$--$280\fdg8$ east of north. Reprocessing restored F158 measurements for 18 candidates, including \poh, and F146 for one other, adding 292 positions to give 3,886 for the initial sample. The second search required combined S/N~$\geq7$ and counterparts in each covered filter and both temporal halves. No candidate passed these cuts at distant-object rates after time shuffling on any of the 18 detectors. The second search measured the stellar PSF and the sky level of each image with SkyDiff (Section~\ref{sec:wide}). The 25 additions contribute 74 positions, three each for 24 tracks and two for one.

Maximum positional differences at the comparison epochs were 0\farcs106 for \citet{Pinho26} and 0\farcs060 for \citet{Mathur26}. The latter set aside R1083S-05.

R1083S-17, R1083S-10 and \uncatobj\ have position angles of $255\fdg3$, $257\fdg0$ and $255\fdg4$, respectively.

\needspace{9\baselineskip}
\startlongtable
\begin{deluxetable}{llrrrrrrrrcr}
\tabletypesize{\footnotesize}
\setlength{\tabcolsep}{3.0pt}
\tablecaption{Selected ecliptic candidates from program 1083\label{tab:cat}}
\tablehead{\colhead{Roman identifier} & \colhead{ID} & \colhead{WFI} & \colhead{$N$} & \colhead{Span} & \colhead{F146} & \colhead{F106} & \colhead{F158} & \colhead{Rate} & \colhead{$\snk$} & \colhead{$r$ (95\%)} & \colhead{$a$}\\
\colhead{} & \colhead{} & \colhead{} & \colhead{} & \colhead{(hr)} & \colhead{(AB)} & \colhead{(AB)} & \colhead{(AB)} & \colhead{(\ash)} & \colhead{} & \colhead{(au)} & \colhead{}}
\startdata
J201106.39$-$195417.5 & \nodata & 17 & 10 & 12.30 & 27.93 & 27.28 & 27.72 & 0.793 & 2.11 & 34.40--97.80 & Y \\
J201143.26$-$194842.2 & P099 & 14 & 114 & 13.77 & 23.86 & 23.85 & 24.00 & 0.807 & 29.38 & 38.85--44.45 & Y \\
J201144.98$-$194957.2 & P106 & 14 & 120 & 13.77 & 25.89 & 25.81 & 25.80 & 0.584 & 8.27 & 51.90--84.00 & Y \\
J201157.91$-$194054.1 & P123 & 15 & 63 & 13.64 & 26.64 & 26.47 & 26.66 & 0.821 & 8.47 & 30.25--48.25 & Y \\
J201217.50$-$193944.5 & M17 & 12 & 18 & 13.12 & 27.54 & 26.96 & 27.28 & 0.835 & 2.67 & 39.00--95.60 & Y \\
J201337.09$-$200857.4$^{+}$ & \nodata & 7 & 3 & 10.76 & 28.45 & 28.26 & 28.38 & 0.835 & 0.04 & 28.75--96.00 & Y \\
J201354.91$-$194735.6 & P102 & 9 & 120 & 13.77 & 25.18 & 24.83 & 24.89 & 0.848 & 18.28 & 39.70--49.25 & Y \\
J201358.04$-$195859.5 & M10 & 8 & 16 & 12.99 & 27.27 & 27.25 & 27.47 & 0.805 & 2.60 & 37.30--98.85 & Y \\
J201401.42$-$200631.1 & P103 & 7 & 120 & 13.77 & 24.32 & 24.24 & 24.46 & 0.830 & 24.29 & 41.00--48.25 & Y \\
J201401.93$-$194814.8 & \nodata & 9 & 7 & 12.30 & 27.87 & 27.47 & 27.63 & 0.931 & 5.34 & 18.35--39.20 & Y \\
J201406.14$-$200350.5 & M05$^{!}$ & 7 & 35 & 13.55 & 26.81 & 26.77 & 26.87 & 0.624 & 5.66 & 42.60--68.30 & Y \\
J201406.47$-$195735.7$^{+}$ & \nodata & 8 & 3 & 10.77 & 28.35 & 28.24 & 28.28 & 0.822 & 3.35 & 11.65--43.30 & \nodata
\enddata
\tablecomments{The electronic table contains all 153 tracks. Names omit Roman-. P and M denote ROMAN-1083E and R1083S identifiers. M12 and M19 correspond to PBR603 and PBR327 \citep{Mathur26}. A superscript $+$ marks second-search additions and $!$ the source set aside by \citet{Mathur26}. WFI identifies the detector, $N$ counts centroids and $\snk$ gives signed curvature significance. The $r$ column spans the nominal 95\% profile set on a 0.05~au grid. Y means $a\leq30$~au costs $\dc>3.84$. Three-position fits depend on filter offsets.}
\end{deluxetable}

\subsection{Sensitivity of the catalog counts}

We tested all 621 rates over $30<r\leq160$~au, adding the projected velocity of \rst\ to $\Delta$ times the observed rate with first-order light time and setting heliocentric radial velocity to zero. All 153 candidates and J201103.34$-$194257.3 permit bound prograde orbits with $a,r>30$~au. We retained the latter among the asteroids because its 1.98~hr arc at 1.937~\ash\ also permits foreground solutions.

Excluding R1083S-05 gives 45 tracks with $\snk\geq5$, 47 requiring $r>30$~au and 104 requiring $a>30$~au. With all candidates, quoted errors alone give 46, 50 and 105. Replacing the correlated terms by a shared 5~mas offset per filter gives 36, 40 and 104. These choices confine 23 and 13 tracks to 30--60~au, respectively. Neither requires $r>60$~au for any object.

\subsection{Photometric variability and diameters}\label{app:diam}

For \poh, mean F146, F106 and F158 flux densities are $160.6\pm2.8$, $172.6\pm3.4$ and $174.5\pm4.0$~nJy (statistical errors). Constant flux gives reduced $\chi^2=0.65$, 0.78 and 0.94, respectively. In F106 and F158 the values are 6.2 and 13.1 for ROMAN-1083E-102 and 16.2 and 11.4 for ROMAN-1083E-103.

At $r=64.19$~au, $\Delta=63.78$~au and phase angle $\alpha=0\fdg83$, the reduced magnitude of \poh\ is
\begin{equation}
H_{146}(\alpha)=m_{146}-5\log_{10}(r\Delta)=7.83
\end{equation}
with distances in au. We calculated a solar AB magnitude $m_{\odot,146}=-26.94$ by integrating the CALSPEC spectrum \texttt{sun\_reference\_stis\_002.fits} over the March 2024 WFI14 photon response \citep{Bohlin14,GSFC24}. The diameter of a sphere of geometric albedo $p_{146}$, neglecting the phase correction, is
\begin{equation}
d=\frac{2~\mathrm{au}}{\sqrt{p_{146}}}
10^{0.2[m_{\odot,146}-H_{146}(\alpha)]}.
\end{equation}
For \poh, the distance limits imply $H_{146}(\alpha)=6.65$--8.75~mag. Flux calibration contributes 2.5\% in diameter. Among tracks confined to 30--60~au, ROMAN-1083E-123 has the smallest nominal diameter at $r=37.2$~au. Its distance limits imply 16.4--42.0~km.

\needspace{9\baselineskip}
\startlongtable
\begin{deluxetable}{rlrrrrrrrrr}
\tabletypesize{\footnotesize}
\setlength{\tabcolsep}{3pt}
\tablecaption{Selected measurements of \poh\ and residuals from the orbit fit\label{tab:ast}}
\tablehead{\colhead{No.} & \colhead{Band} & \colhead{MJD} & \colhead{$\alpha$} & \colhead{$\delta$} & \colhead{$\sigma_E$} & \colhead{$\sigma_N$} & \colhead{$m$} & \colhead{$\sigma_m$} & \colhead{$O-C_E$} & \colhead{$O-C_N$}\\
\colhead{} & \colhead{} & \colhead{(UTC)} & \colhead{(deg)} & \colhead{(deg)} & \colhead{(mas)} & \colhead{(mas)} & \colhead{(AB)} & \colhead{(mag)} & \colhead{(mas)} & \colhead{(mas)}}
\startdata
1 & F146 & 61313.6826172 & 302.93842291 & $-19.83233157$ & 10.4 & 9.4 & 25.884 & 0.076 & $-1.9$ & 1.5 \\
13 & F146 & 61313.7256398 & 302.93824914 & $-19.83237176$ & 13.6 & 11.2 & 25.893 & 0.093 & 2.7 & $-6.3$ \\
24 & F146 & 61313.7650771 & 302.93808600 & $-19.83240920$ & 9.2 & 7.7 & 25.853 & 0.078 & $-7.6$ & $-15.9$ \\
25 & F106 & 61313.8440480 & 302.93776995 & $-19.83247273$ & 10.6 & 10.5 & 25.654 & 0.093 & 3.8 & 5.2 \\
48 & F106 & 61313.9265079 & 302.93743688 & $-19.83254607$ & 14.4 & 12.4 & 25.731 & 0.100 & $-0.4$ & 0.8 \\
72 & F106 & 61314.0125531 & 302.93709345 & $-19.83262360$ & 13.1 & 12.5 & 25.771 & 0.114 & 2.8 & $-8.8$ \\
73 & F158 & 61314.0877658 & 302.93679128 & $-19.83268699$ & 16.9 & 14.4 & 25.859 & 0.130 & $-6.3$ & $-2.5$ \\
96 & F158 & 61314.1702257 & 302.93646733 & $-19.83275282$ & 11.5 & 11.2 & 25.490 & 0.095 & 2.8 & 16.4 \\
120 & F158 & 61314.2562708 & 302.93612777 & $-19.83283051$ & 16.9 & 16.2 & 25.938 & 0.133 & 0.9 & 2.3
\enddata
\tablecomments{Times are the numeric UTC epochs used in the fit. No.\ gives the position index within the track. We list the tabulated single-frame errors before adding the two correlated terms. The complete electronic table includes all candidates.}
\end{deluxetable}
\section{Image calibration and timing of the astrometry}\label{app:processing}

The observations preceded the initial focus adjustment \citep{STScI26}. We tested centroid shifts with subpixel position and PSF shape. Extended emission can also shift comet photocenters. Examples include HST jets in 2I/Borisov \citep{BolinLisse20}, \textit{JWST}/MIRI gas and dust in 3I/ATLAS \citep{Belyakov26a,Belyakov26b,BolinDelbo26} and aperture-dependent positions of C/2024 R4 (PANSTARRS) in \rst\ images \citep{BolinR426}.

We corrected the $\sim4\arcsec$ offset from Gaia DR3 \citep{Gaia23} for asteroids in F106 exposure 27 on WFI10. We used this image only for photometry for nine distant candidates.

In the eight strips of Figure~\ref{fig:field}, we used 385 stars for planting and 383 others for recovery. Three concentric circular Gaussians fitted to each detector, filter and sample gave median FWHMs of $0\farcs1619$, $0\farcs1574$ and $0\farcs1622$ in F146, F106 and F158.

For the independent search, each pixel's temporal scatter was 1.4826 times its median absolute deviation. With $s$ the median scatter in the strip interior, we masked pixels with scatter outside $0.23s$--$2.6s$, undefined medians or median levels more than $5s$ below or $7s$ above the sky. A one-pixel expansion brought the masked fractions to 6.37\%, 3.63\% and 4.78\% in F146, F106 and F158, respectively. We recomputed and subtracted each filter median after planting.

For 456 stationary sources on WFI05, 08, 12, 14 and 16, we fitted shifts and slopes against detector $x$ per coordinate and exposure, holding out one-fifth of the stars in turn. Adding first harmonics of both pixel phases reduced scatter in apparent deflection from 2.89--6.57 to 0.76--1.12~mas with the temporal weights of \poh. We omitted this correction for moving sources, which cross many pixels.

For 1,089 asteroid exposures the UTC times agree with header midpoints within 0.5~ms. Catalog modified Julian dates are 0.995--1.004~s later. Switching conventions changed inverse range by $<0.00011\sigma$ for all 138 tracks with three or more positions. A common 3~s shift changed it by $<10^{-5}\sigma$.

We retained the reported stack epochs. Of 47 stacks missing interior exposures, 17 admit multiple frame lists within 1.1~ms of the mean. Endpoint midtimes changed 11 fits by $>1\sigma$. Six centroid groups in the second search have different exposure and flux counts. Using photometric epochs for J201406.47$-$195735.7 shifts F158 by 360~s and inverse range by $1.51\sigma$. A possible asteroid crossing remains unverified in WFI06 F146 exposure 2 of J201339.84$-$194502.8.

\subsection{Asteroid calibration and correlated errors}\label{app:caltest}

The 37 long arcs contain 4,075 of 5,448 accepted asteroid positions. We fitted position, angular velocity, $r$ and radial velocity with light time and solar gravity, without a main-belt prior or rescaling by reduced $\chi^2$. We treated mid-arc Horizons distances as exact.

For each sky coordinate independently, we adopted
\begin{equation}
\begin{aligned}
C_{ij}={}&\sigma_i^2\delta_{ij}+s_f^2\,\mathcal I(f_i=f_j)\\
&+s_t^2\exp(-|t_i-t_j|/\tau),
\end{aligned}
\label{eq:cov}
\end{equation}
where $\sigma_i$ includes the 1.5~mas frame uncertainty and $\mathcal I$ is unity for measurements in the same filter and zero otherwise. We used $s_f=1.5$~mas, $s_t=1.0$~mas and $\tau=1.5$~hr, allowing the drift to persist across filter gaps. A Gaussian time correlation on the same scale put 26 and 36 asteroids within 1 and $2\sigma$. For each of 1,000 random partitions we estimated the amplitudes on one subset, tested them on the other, and reversed the subsets. Agreement was 68.3\% and 93.8\%, respectively. The partitions reuse detector fields.
\section{Observer motion and orbit fitting}\label{app:orbit}

\subsection{The trajectory of \rst}

We interpolated the heliocentric ICRF state of \rst\ (spacecraft $-211$) with a cubic Hermite spline through 30~min JPL Horizons vectors \citep{Giorgini96}, using $\mathrm{TDB}-\mathrm{UTC}\simeq69.18$~s. Barycentric predictions differed from the 120 WFI14 header positions by up to 116.2~km. Removing constant and linear terms reduced the maximum residual to 1.62~m, testing trajectory curvature independently of the absolute clock.

\subsection{The inverse range}

We centered each tangent plane on the candidate's mean right ascension and declination. Let $u=t-t_0$ with $t_0$ at UTC MJD~61313.969444. For a constant source in $n$ equally spaced exposures spanning $H$ between first and last starts, the time variance is
\begin{equation}
 \sigma_{\rm exp}^2=\frac{H^2(n+1)}{12(n-1)}+\frac{T^2}{12},
\end{equation}
where $T=294$~s and the first term vanishes for a single exposure. We added $\sigma_{\rm exp}^2\ddot{\vec{R}}(t)/2$ to the observer displacement in Equation~(\ref{eq:bend}). Let $\vec{d}$ be the corrected displacement before projection and $d_\parallel$ its line-of-sight component.

Including the change in apparent rate with observer range gives an angular displacement $\kappa\vec{K}$ to first order in $\kappa$, with
\begin{equation}
 \vec{K}=-P\vec{d}+
 \vec{\omega}\left[V_{0,\parallel}(u^2+\sigma_{\rm exp}^2)+u d_\parallel\right].
\end{equation}
Here $V_{0,\parallel}=\dot{\vec{R}}(t_0)\cdot\vec{s}$ and $\vec{\omega}$ is the measured angular velocity in radians per unit time. For this estimate we assumed zero heliocentric velocity along the sightline and updated the perspective term twice from the initial reflex fit.

For each coordinate we whitened the data, $\vec{K}$ and columns $(1,u)$ with $L^{-1}$, where $LL^{\rm T}$ is the covariance in Equation~(\ref{eq:cov}). We removed the two whitened columns by QR decomposition. Concatenating east and north residuals for the data and model coefficient into $\vec{y}$ and $\vec{k}$, respectively, gives
\begin{equation}
 \widehat{\kappa}=\frac{\vec{k}^{\rm T}\vec{y}}{\vec{k}^{\rm T}\vec{k}},
 \qquad \sigma_\kappa=(\vec{k}^{\rm T}\vec{k})^{-1/2}.
\end{equation}

\subsection{Bound solutions and distance thresholds}\label{app:bound}

At each trial $r$ in Section~\ref{sec:profile}, we expanded heliocentric motion through solar acceleration about mid-arc and linearized light time about the measured rate. Eliminating both position offsets left a minimization of $\|A\vec{v}-\vec{b}\|^2$ over the three heliocentric velocity components in whitened coordinates. If the unconstrained speed exceeded the limit, we solved
\begin{equation}
 (A^{\rm T}A+\lambda I)\vec{v}=A^{\rm T}\vec{b}
\end{equation}
by bisection in $\lambda>0$ until the speed reached the limit. Refining the semimajor axis test from 0.05 to 0.001~au within 0.10~au of both minima preserved all classifications for the 138 tracks with at least three positions.

We sampled $r$ at 0.05~au intervals and evaluated
\begin{equation}
D_r(r_c)=\min_{r\leq r_c}\chi^2(r)-\min_r\chi^2(r).
\label{eq:test}
\end{equation}
A lower limit exceeds $r_c$ when $D_r(r_c)>3.84$, even for a disconnected profile set. To test $a\leq a_c$, we imposed the vis-viva restriction at each $3~\mathrm{au}\leq r\leq2a_c$,
\begin{equation}
v^2\leq GM_\odot\left(\frac{2}{r}-\frac{1}{a_c}\right)
\label{eq:a}
\end{equation}
and compared the constrained and unrestricted minima.

\subsection{Constraints on the orbital plane}

At each radius we resolved velocity along increasing heliocentric ecliptic longitude, latitude and radius into $v_\lambda$, $v_\beta$ and $v_r$, respectively. Angular momentum gives
\begin{equation}
\cos i=\cos\beta\,v_\lambda/(v_\lambda^2+v_\beta^2)^{1/2}.
\end{equation}
For $I\leq90^\circ$ and $|\beta|\leq I$, the boundary $i=I$ comprises two half-planes given by
\begin{equation}
(v_\lambda,v_\beta)=w(c,\ \pm\sqrt{1-c^2}),\quad
 c=\cos I/\cos\beta,\quad w\geq0 .
\end{equation}
For a violated constraint we minimized over $w,v_r$ on both boundaries subject to the escape speed, refitting at $w=0$ if necessary. At $|\beta|>I$, $i\leq I$ is impossible. We refined minima over 3--160~au to 0.001~au. An independent singular value decomposition reproduced all 1,020 decisions (102 tracks, five thresholds, two inequalities).

Both directions of motion were allowed without a semimajor axis cut.

\subsection{Orbit fit for \poh}\label{app:pinho}

For \poh, $(\dot{\alpha}\cos\delta,\dot{\delta})=(-0.565,-0.130)$~\ash\ and $\kappa=0.01569\pm0.00190$~au$^{-1}$. The two-body fit gives $\chi^2=219.05$ for 234 nominal degrees of freedom. East and north rms residuals of 12.66 and 13.25~mas compare with median errors of 13.8 and 12.9~mas.

We fitted sky position and rates at reception and $r,v_r$ at emission. We used ERFA's \texttt{epv00} for the Sun, fourth-order two-body propagation and three light-time iterations at each of three Gauss--Legendre nodes per exposure. Direct evaluation checked extrema interpolated on a $13\times6$ Chebyshev grid in $1/r,v_r$. Numerical integration agreed within $10^{-6}$~mas in 32 trials. Table~\ref{tab:elements} uses the J2000 ecliptic at JD~2461314.0~TDB.
\section{Artificial sources and survey selection}\label{app:inj}

\subsection{Orbits and calibrated images}

On WFI02, 05, 06, 08, 11, 12, 16 and 17 we planted 96 objects per detector in each of 100 realizations on zero-based rows 2053--2307, keeping objects 14 pixels apart. Each distance in Table~\ref{tab:eff} had 400 trials per F146 magnitude (23, 24, 25, 25.9, 26.5, 27, 27.5, 27.75, 28, 28.25, 28.5, 29.5). We drew F106$-$F146 and F158$-$F146 uniformly on $[-0.2,0.3]$ and $[-0.3,0.2]$~mag. Sinusoids had peak-to-peak amplitudes of 0, 0.25, 0.50 or 1.0~mag, random phases and log-uniform periods of 2--18~hr.

The first catalog search linked two previously cataloged tracks in the original strips.

Midpoints lay within $140<x<3948$ and $2124<y<2236$ pixels. We redrew 11,532 to reduce overlaps and edge losses. Counting all redraws as losses and weighting by local pixel area gives 4.98~arcmin$^2$ for recovery and 0.13~arcmin$^2$ for $5\sigma$ curvature at F146~$=28$. This alternative penalizes artificial overlaps.

For 75\% of trials we drew eccentricities uniformly on $[0,0.45]$ and transverse tilts within $20^\circ$ of prograde. The rest extended to 0.95 and $60^\circ$. True anomaly was uniform in angle. We sampled two-body positions with light time five times per exposure and added Poisson noise at 1.70 electrons per DN, retaining calibrated backgrounds, masks and first-exposure coordinates.

\needspace{25\baselineskip}
\startlongtable
\begin{deluxetable}{rrrrrrrr}
\tabletypesize{\footnotesize}
\setlength{\tabcolsep}{5.5pt}
\tablecaption{Recovery of synthetic objects in the 120 exposures\label{tab:eff}}
\tablehead{\colhead{$r$} & \colhead{Recovered} & \colhead{Efficiency} & \colhead{Bias} & \colhead{Abs. error} & \colhead{Coverage} & \colhead{$N_{>60}$} & \colhead{$f_{>60}$}\\
\colhead{(au)} & \colhead{} & \colhead{(\%)} & \colhead{(\%)} & \colhead{(\%)} & \colhead{(\%)} & \colhead{} & \colhead{(\%)}}
\startdata
20 & 2322 & 48.4 & 0.00 & 2.50 & 96.38 & 0 & 0.00 \\
30 & 3139 & 65.4 & $-0.67$ & 3.67 & 97.04 & 0 & 0.00 \\
40 & 3300 & 68.8 & $-0.75$ & 4.75 & 96.42 & 0 & 0.00 \\
45 & 3334 & 69.5 & $-0.89$ & 5.33 & 96.49 & 2 & 0.06 \\
50 & 3349 & 69.8 & $-1.40$ & 6.00 & 96.63 & 2 & 0.06 \\
55 & 3347 & 69.7 & $-1.82$ & 6.73 & 96.68 & 12 & 0.36 \\
58 & 3319 & 69.1 & $-2.41$ & 6.90 & 97.50 & 11 & 0.33 \\
59 & 3334 & 69.5 & $-2.03$ & 6.78 & 96.76 & 17 & 0.51 \\
60 & 3354 & 69.9 & $-2.33$ & 7.50 & 96.69 & 26 & 0.78 \\
61 & 3348 & 69.8 & $-2.46$ & 7.70 & 96.24 & 38 & 1.14 \\
62 & 3358 & 70.0 & $-2.58$ & 7.74 & 97.05 & 35 & 1.04 \\
65 & 3325 & 69.3 & $-2.92$ & 7.85 & 97.65 & 85 & 2.56 \\
70 & 3331 & 69.4 & $-3.86$ & 8.43 & 97.93 & 628 & 18.85 \\
80 & 3307 & 68.9 & $-5.12$ & 10.13 & 97.97 & 2129 & 64.38 \\
100 & 3233 & 67.4 & $-8.50$ & 14.40 & 92.85 & 3180 & 98.36 \\
150 & 2634 & 54.9 & $-11.87$ & 11.87 & 95.29 & 2604 & 98.86
\enddata
\tablecomments{Each row includes 4,800 input objects. Efficiency is the fraction recovered. The remaining columns refer to the recovered objects only. Bias and absolute error are the medians of $(\hat r-r)/r$ and its absolute value. Coverage is the fraction with $\dc\leq3.84$ at the input radius. $N_{>60}$ and $f_{>60}$ give the number and percentage with nominal 95\% lower limits beyond 60~au. The upper grid boundary at 160~au affects the most distant trials.}
\end{deluxetable}

\subsection{Detection and association}

Six-exposure blocks used initial motion $(-6,+2.5)$~pixels~hr$^{-1}$. The 72- and 120-frame searches tested 1,540 and 4,898 velocity pairs over $[-13.8,-1.8]$ and $[-1.8,+7.6]$~pixels~hr$^{-1}$ on the two axes. Minimum scores were 7.8 overall and 3.25 in both interleaved subsets, with scores above unity in at least one-third of the blocks. The scores include a search over velocities and lack a single-trial significance.

PSF fits to groups of six or twelve native images required at least four positions with S/N~$\geq4.5$, two filters, 64\% of the span between group centers and reduced $\chi^2\leq4$ in the signed fit. We profiled $r$ every 0.1~au using Equation~(\ref{eq:cov}) and evaluated $\dc$ at the input distance. Keeping the closest match within two pixels rms along each track excluded 110 duplicates and 193 unassociated tracks.

The peak and refinement stages matched 59,072 and 52,023 inputs. Recovery averaged 66.7--69.3\% on seven detectors and 56.9\% on WFI12. Linear interpolation on the faint side gives detector-specific 50\% limits of 27.89--28.06~mag for detection and 26.66--26.91~mag for $5\sigma$ curvature.

At F146~$=27$, recovery reached 97\% in both the 0.6 and 1.0~\ash\ bins. The fractions of all plants with $5\sigma$ curvature were 28\% and 87\%, respectively. Across all magnitudes, 30,909 of 31,966 recoveries with $\snk\geq5$ (96.7\%) included the input distance in their nominal 95\% intervals.

\subsection{False associations and validation tests}\label{app:controls}

Within-filter shuffles used 64 scenes with 6,144 artificial sources. Requiring 60\% of scheduled centroid groups and a bound-orbit fit probability $\geq0.001$ eliminated all 131 shuffled tracks but lost 4,650 correct matches. Earlier shuffles informed these cuts. Repeated scenes share background noise.

We repeated 768 trajectories on four strips with empirical PSF corrections from 192 stars, redistributing 5.4--7.9\% of the flux while keeping radial recovery templates. Noise and trailing also differed. Both runs recovered 501 sources. The 495 shared recoveries had median absolute fractional errors of 8.43\% and 7.80\% and a median absolute distance change of 1.0~au. None of 358 recovered straight tracks reached $\snk=5$.

For the 24 new three-position tracks we simulated 4,096 realizations at each of six radii. The median expected $\snk$ at 60~au was 0.81. At 45~au, independent errors give a 30\% chance that at least one track reaches the observed maximum of 3.35 (J201406.47$-$195735.7).

\subsection{Tests of the catalog searches}\label{app:catalogtests}

We tested the first search over 20--150~au and F146~$=26$--29.5 with tracks contained in the strips. We rebuilt filter medians and reproduced masks, motion grids, refinement and automated cuts through two-filter linking, omitting visual vetting. Recovery was interpolated in 0.25~mag bins. At 28--28.5 we linked 810/1,728, 577/1,536, 219/768 and 55/384 across 30--60, 60--83, 83--100 and 100--150~au, respectively.

The second test planted 2,149 objects before median subtraction on all 18 detectors, using bright-candidate colors and motions near and away from reference tracks. Of 1,345 reaching S/N~$\geq7$ overall and $\geq3$ in each filter and temporal half, 825 passed the velocity cut. We interpolated limits between adjacent 0.2~mag bin centers. Neither test gives combined completeness.

For Section~\ref{sec:stackyield} we normalized each slope to 76 first-search detections at $26\leq m<28$ including linking efficiency. For $\alpha=0.333$, integrating the second search's preselection efficiency over $26.5\leq m<29.7$ gives 121 candidates plus 24 observed at $m<26.5$. We equated measured and input magnitudes. For $k$ visits we shifted the curve by $1.25\log_{10}k$~mag, extending its first bin to brighter magnitudes and assuming independent noise and unchanged coverage.

\subsection{Sensitivity of the brightness and inclination tests}\label{app:counttest}

Conditioning on the detection count, we multiply the normalized magnitude density over the 76 measured magnitudes to obtain $\mathcal L(\alpha)$.
\begin{equation}
 p(m\mid\alpha)=
 \frac{\epsilon(m)\,10^{\alpha(m-26)}}
 {\displaystyle\int_{26}^{28}\epsilon(u)\,10^{\alpha(u-26)}\,du}.
 \label{eq:lf}
\end{equation}
For the observed counts $\epsilon=1$. The endpoint estimate $\log_{10}(89/13)/2=0.418$ includes 13 brighter objects outside the fit. For $\alpha=0$, $-2\Delta\ln\mathcal L=13.21$. Refitting 50,000 simulated samples gives a Kolmogorov--Smirnov probability of 0.74 for $D=0.061$. Fixed slopes of 0.29, 0.32 and 0.49 give likelihood-ratio $p$-values of 0.72, 0.98 and 0.071.

The relative likelihood $\mathcal L(\alpha)/\mathcal L(\hat\alpha)$ equals one at the best fit. The nominal 68\% and 95\% intervals correspond to $-2\Delta\ln\mathcal L\leq1$ and 3.84, respectively. Omitting one detector at a time gives $\alpha=0.294$--0.362. Truncating at 27.75 gives 0.345. For $\epsilon$ equal to the linked fraction per 0.25~mag input bin, equating measured and input magnitudes gives 0.333 for all plants and 0.328 for 30--60~au.

At true magnitude $u$, we adopted Gaussian scatter of 0.10~mag (median formal error 0.11~mag at $27.75\leq m<28$) and bias $0.08+0.05(u-27)$ clipped to 0--0.13~mag. We convolved linked counts over $25\leq u<29.5$ with constant efficiency below 26, then normalized over the measured interval. At fixed magnitude we ignored color, position and velocity dependence.

We repeated the nominal $5^\circ$ inclination fits with $s_f=5$~mas and $s_t=0$ or 1~mas in Equation~(\ref{eq:cov}). Two-sided rank probabilities include the observed assignment and 99,999 random permutations of magnitude ranks within each sample. These exploratory tests assume exchangeability, use overlapping samples and omit corrections for multiple comparisons and magnitude-dependent errors.

The Spearman correlation between $|\dot{\beta}|$ and F146 magnitude is $\rho=0.239$ ($p=0.0075$) for the 124 first-search candidates with F146 measurements. Restricting the sample to $26\leq m<28$ gives $\rho=0.209$ ($p=0.071$). Combining both searches over the full range gives $\rho=0.102$ ($p=0.22$).

\subsection{Pointing, inclination and apparent speed}\label{app:projection}

At 40~au we integrated circular orbits over all detectors including the observer displacement, with uniform node and phase and density $\propto\sin i\,\exp[-i^2/(2\sigma_i^2)]$ for $\sigma_i=2^\circ$, $5^\circ$ and $15^\circ$. The comparison averages fields at $\pm5^\circ$ latitude at fixed longitude, depth and crowding.

We used 53,000 orbits from the 2026 February 24 release of the OSSOS Models 1.0 classical component\footnote{\href{https://github.com/OSSOS/OSSOS_Models/tree/be409bbd5a1ef2922e615cec3a0af6141700f543/Classical}{OSSOS Models, Classical branch, revision be409bbd.}}. We kept $a$, $e$, $i$ and node fixed and advanced mean anomaly under solar gravity from JD 2453157.5 to the midvisit emission time, treating elements as heliocentric and epochs as TDB. The model is uniform in argument of perihelion. We sampled 128 equally spaced orientations within $\pm1^\circ$ of closest alignment at the calculated radius. All others miss the field. Equal weights for detector intersections gave 77.6\% below $5^\circ$, compared with 77.7\% for 64 orientations. The realization ends at $H_r=8.66$ and has a maximum aphelion of 60.67~au. We applied no F146 cut. Extrapolation to fainter objects assumes similar orbits.

At $30\leq r<60$~au and $26\leq m_{\rm in}<28$, the first search linked 1,411 of 1,422 artificial tracks with $i<5^\circ$ and 5,363 of 5,490 with $i\geq5^\circ$. For the second search we applied only the velocity cut to true projected model rates, ignoring measurement errors and brightness.

Projecting both relative velocity components with light time gave the cold-component fit for total speed $\mu$.
\begin{equation}
\frac{r_{\rm rate}}{\mathrm{au}} =
 58.32\left(\frac{\mu}{1~\ash}\right)^{-1}-27.96 .
\label{eq:rate}
\end{equation}
We assigned orbits by catalog row number modulo five and predicted each group's distances from fits to the other four, keeping all orientations of each orbit together. For the recovery calculation we weighted each speed bin by its share of model intersections. At fixed speed the simulated distances, position angles, colors and rotational amplitudes retain their input distributions.

\subsection{Upper limits from the angular speeds}\label{app:faint60}

We adopted the 0.70~\ash\ boundary from the second search's injection tests. Refitting the catalog positions gives 0.577 and 0.664~\ash\ for the slowest tracks, versus 0.575 and 0.655~\ash\ in the catalog, with unchanged classifications for all 35.

Of the 20,539 linked artificial tracks, 20,084 included F146. We used their recovered speeds and the orbit mixture in Appendix~\ref{app:inj}, with uniform tilts and true anomalies.

Each track received weight $(\Delta r/r)10^{0.32(u-28)}$ times the probability of measuring $28\leq\mathrm{F146}<28.5$ at input magnitude $u$ (Appendix~\ref{app:counttest}). The bin width $\Delta r$ corrects for equal numbers injected at unequal spacings. We assumed the same magnitude law on both sides of 60~au. At $R_{\max}=100$~au the weighted linking efficiencies with F146 are $e_{\rm n}=0.602$ for the near population and $e_{\rm d}=0.454$ for the distant one. These include scattering across magnitude limits.

Let $p$ be the probability of a slow detection and $g$ the distant fraction among detections. If a fraction $s$ of distant detections are slow, $p\geq gs$ because nearer objects can also move slowly. For two slow detections in 35 independent trials, the exact one-sided binomial upper limit is $p_{95}=0.1692$. The corresponding limits on $g$ and the distant fraction $f$ in the field before detection losses are
\begin{equation}
 g_{95}=\min(1,p_{95}/s),\qquad
 f_{95}=\frac{g_{95}e_{\rm n}}{g_{95}e_{\rm n}+(1-g_{95})e_{\rm d}}.
 \label{eq:faint60}
\end{equation}
For free radial weights we maximized $e_{\rm n}$ over the near bins and minimized $e_{\rm d}(s-p_{95})$ over the distant bins, retaining the simulated distribution within each bin.

For $R_{\max}=100$~au, omitting one strip at a time gave 22.1--22.7\%. Speed thresholds of 0.65 and 0.75~\ash\ gave 18.7\% and 30.5\%, respectively. Restricting the distant population to the broader orbit component at 60--61~au raised the limit to 65.0\%. The nominal limits include counting uncertainty alone. We assume negligible contamination, equal retention after linking and the same efficiencies across the field as in the eight strips. The electronic table gives the alternative models.

\section{Archival searches and repeat visits}\label{app:archive}

We searched 314 images from Subaru Hyper Suprime-Cam (HSC), DECam on the Blanco telescope and MegaCam on the Canada--France--Hawaii Telescope (CFHT) \citep[Table~\ref{tab:archive}]{Miyazaki18,Flaugher15,Boulade03}. We obtained 24 of 58 HSC visits. Of 408 trial orbits with $q\geq30$~au meeting the Subaru and CFHT field criteria, 141 crossed active detectors in all 158 DECam exposures.

\begin{table}[!t]
\centering
\caption{Archival observations used in the joint search for \poh}\label{tab:archive}
\small
\setlength{\tabcolsep}{1.8pt}
\begin{tabular*}{\columnwidth}{@{\extracolsep{\fill}}llcrrr@{}}
\hline\hline
Date (UT) & Camera & Band & $N\times t$ (s) & $n$ & S/N \\
\hline
2017 Jul 23--24 & HSC & $r2$ & $24\times240$ & 112 & 2.93 \\
2019 Nov 20--21 & DECam & $r$ & $156\times40$ & 136 & 4.85 \\
2020 Jun, Jul & MegaCam & $gri$ & $132\times205$ & 123 & 2.80 \\
2022 Aug 29--30 & DECam & $VR$ & $400+430$ & 101 & 2.33 \\
\hline
\end{tabular*}
\par\smallskip
\begin{minipage}{\columnwidth}
\footnotesize
We used 22 HSC exposures on July 23 and two on July 24. We used 44 MegaCam exposures each on June 27, June 28 and July 24. The last two columns give the number of trial positions with at least half the available weight on every night in the row and the largest combined S/N among them.
\end{minipage}
\end{table}

We registered images to Gaia DR3, matched stellar PSFs, subtracted stationary sources and stacked along predicted paths. Nightly S/N weights used the artificial-source response times the square root of the unmasked weight fraction, assuming constant brightness, $g-r=0.60$ and $r-i=0.25$~mag. Separate DECam nightly references reduced the strongest 2019 signal from 6.93 to 1.21 on one night and changed the other from $-0.17$ to $-0.96$.

We sampled $\pm40\farcs5$ offsets every $0\farcs30$ along and across the June 27 locus and projected them to other nights. The highest peak (S/N~6.88) was a source moving west at 2.21~\ash\ on 2017 July 23, faster than the predicted 1.67--1.86~\ash. Native-pixel PSF fits reduced a second peak near a star from 5.08 to 1.97.

After masking the faster source we required $>55\%$ weight throughout a $5\times5$ grid on at least two CFHT, one HSC and two DECam nights. Displacing camera maps relative to one another matched or exceeded the remaining peak (5.42) in 78 of 100 trials. We chose the tests after inspecting the peaks.

For 480 sources planted in MegaCam images before subtraction, displacing the three nights gave a 95th percentile maximum of 6.26. At $m_r=26.5\pm0.25$ and $27.0\pm0.25$, 80/81 and 29/78 well-covered sources exceeded this threshold, respectively (80/108 and 29/108 including masks).

A stack of 46 MegaCam images from 2020 July 20 at the circular prediction of 1.91~\ash\ gave S/N~$=0.66$. These optical tests supply no direct F146 limit.

\subsection{Cadence and simulated returns}\label{app:cadence}

Comparing pre-F158 positions, an equal number at even ranks over the visit and all positions gave $\snk=3.15$, 5.84 and 8.27 for \poh. Rank selection changes filters and stack sizes. For 17 bright objects with eight individual positions per filter, extending the span from 8.95 to 13.77~hr improved precision by a factor of 2.12. Doubling the number at the longer span gained a further factor of 1.29.

Each longer simulation in Table~\ref{tab:cadence} used 16 orbits and 256 noise realizations per orbit. The signed inverse-range test assumes known positions and the same drift model. The distance test in Figure~\ref{fig:recovery} instead assumes bound motion.

For Table~\ref{tab:return}, we held the measured first visit fixed and used the best-fitting angular positions and rates for $(r,v_r)=(58,0)$, $(65,-3)$, $(65,0)$, $(65,+3)$, $(68.02,0)$, $(75,-2)$ and $(75,+2)$ in au and \kmsu. We propagated each orbit with light time and perturbations from Venus, Earth, the Moon, Mars and the four giant planets. We assumed a known spacecraft trajectory, correct identification and no offset between visits. The paired trials used independent Gaussian errors. The 90-day example at $23^\circ$ solar elongation tests geometry only, without scheduling constraints.

For the seven orbits, maximum pairwise separations seen from \rst\ at 1, 7, 30, 90 and 365 days after JD~2461314.470245 TDB were $0\farcs11$, $5\farcs59$, $105\arcsec$, $904\arcsec$ and $1991\arcsec$, respectively. The electronic table gives all 35 predictions. Other permitted orbits can fall outside this area.

\section{Image measurements in program 1400}\label{app:wide}

\subsection{Inclinations from catalog rates}

At December 25, 16:48 UTC (the epoch of the 14 records checked), we transformed rates to heliocentric velocities and derived J2000 inclinations from angular momenta. Bound radial velocities allow 30--33 objects above $30^\circ$. Perturbing speeds, position angles and distances by half the final digit and distances by one additional quoted error gives 19--45 and median $i=19\fdg9$--$22\fdg0$. Catalog covariances are unavailable.

\subsection{Stacking and astrometry}

For Figure~\ref{fig:widestack}, we differenced images smoothed at 0.7 and 3.5 native pixels, resampling to $0\farcs055$. Controls every $0\farcs55$ at radii $1\farcs1$--$3\farcs3$ set the median and scatter (1.4826 times the median absolute deviation). We normalized images and took pixelwise medians at $\geq80\%$ coverage. Central contrasts relative to 92--104 controls were 4.99--25.22 for curved paths and $-1.55$ to 2.16 for straight paths. These ratios lack a Gaussian significance calibration.

In calibrated $9\times9$ pixel patches we fitted a sky plane and a pixel-integrated Gaussian core and halo with three-point quadrature along the trail. For each same-filter sequence with consecutive midpoints at most 0.06~day apart, we fitted a common flux and angular offset from the preliminary path. Each sequence gives one position at its information-weighted epoch, with a curvature correction below 0.2~mas. We screened peak and mean-square residuals and required S/N~$\geq4.5$ and offsets within 150~mas. Of 165 additional exposures, 68 failed the S/N cut, six failed the residual check, four F129 images of RM000498 showed blending and two lay near detector edges. One listed F106 exposure of RM000477 failed the residual check.

We checked all 307 pipeline registrations against Gaia DR3 and retained them. Local translations from repeated sources changed distances by at most 0.11~au. We scaled formal coordinate uncertainties by 1.25, preserving east--north correlations. For each coordinate we added 8~mas per group in quadrature and allowed shared offsets per filter (5~mas) and UTC date (10~mas), using each group's first exposure date. We also tested 15, 15 and 25~mas, respectively.

\subsection{Checks on the positions and distances}

We planted 5,888 offset sources on nearby backgrounds, varying subpixel position, core width and halo. Among 5,455 accepted trials, 94.5\% of coordinate residuals lay within 1.96 formal standard errors and 97.8\% within 1.96 times the enlarged statistical uncertainties. These tests reuse sky pixels and assume the measured flux and successful centroiding. They constrain coordinate errors alone. Distance interval coverage near 100~au remains uncalibrated.

We fitted heliocentric two-body motion with light time, the predicted Horizons trajectory of \rst\ \citep{Giorgini96} and the speed limit in Section~\ref{sec:profile}. All ten minima reach the escape boundary, but fixing radial velocity at zero at each fitted distance increases $\chi^2$ by less than 0.56. Orbital energies remain poorly constrained. Allowing extra core noise for 2015~TP$_{362}$ and 2017~RZ$_{137}$ gave 40.88 and 38.67~au, respectively. Their Horizons distances of 40.81 and 38.77~au lie within the nominal 68\% intervals.

For RM000437 the 15 additional images alone give 98.86~au (91.56--107.53~au). Omitting one date at a time from the four-filter fit gives best fits of 99.02--100.21~au.

\subsection{Sensitivity of the distances to observation times}\label{app:widetime}

Following \citet{Buie13}, we assigned positions and times to the same epoch. Seven single exposures use UTC header midpoints. For 85 joint fits we added the measured offset to the predicted position at $t_{\rm eff}=\sum_i w_i t_i/\sum_i w_i$, where $t_i$ is the midpoint and $w_i$ sums squared sky-position derivatives over pixels with the fit weights.

\citet{MicheliHoller26} find that conservative timing errors often suffice for TNOs in \textit{JWST}/NIRCam images, while fast objects can require row and readout corrections. In all 226 \rst\ images one read (3.16247~s) corresponds to 0.59--1.13~mas of motion against a median error of 16.5~mas per coordinate.

We refitted all ten tracks at fixed covariance with the observer position recomputed at each trial epoch (Table~\ref{tab:widetime}). We tested a common delay of one read and opposite shifts of half a read in the middle and outer halves of the arc.

The unweighted mean differed from $t_{\rm eff}$ by a median 35.8~s, equivalent to 9.8~mas. Propagating positions to the new epochs reduced the maximum distance shift from 0.76 to 0.0016~au. The same eight candidates retained nominal 95\% lower limits above 60~au in every test.

\begin{table}[!t]
\centering
\caption{Sensitivity of program 1400 distances to timing}\label{tab:widetime}
\small
\setlength{\tabcolsep}{3pt}
\begin{tabular*}{\columnwidth}{@{\extracolsep{\fill}}lrrr@{}}
\hline\hline
Timing test & Median $|\Delta r|$ & Maximum $|\Delta r|$ & $\sum\chi^2_{\min}$ \\
 & (au) & (au) & \\
\hline
Adopted epochs & \nodata & \nodata & 56.14 \\
All epochs later by one read & $<0.0001$ & $<0.0001$ & 56.14 \\
Middle later, ends earlier & 0.020 & 0.029 & 56.19 \\
Middle earlier, ends later & 0.020 & 0.029 & 56.14 \\
Mean times, fixed positions & 0.120 & 0.757 & 170.75 \\
Mean times, propagated positions & 0.00014 & 0.00157 & 56.13 \\
\hline
\end{tabular*}
\par\smallskip
\begin{minipage}{\columnwidth}
\footnotesize
$|\Delta r|$ is the absolute change in best-fitting heliocentric distance from the fit at the adopted epochs. The last column sums the minimum $\chi^2$ over the ten tracks. The last two rows use the same unweighted mean times.
\end{minipage}
\end{table}

\end{document}